\pdfoutput=1
\documentclass[pdflatex,sn-nature,nolineno]{sn-jnl}

\usepackage{graphicx}
\usepackage{amsmath,amssymb}
\usepackage{booktabs}
\usepackage{xcolor}
\usepackage{array}
\usepackage[T1,OT1]{fontenc}
\DeclareTextAccentDefault{\k}{T1}
\newcolumntype{P}[1]{>{\raggedright\arraybackslash}p{#1}}
\graphicspath{{figures/}}

\unnumbered
\begin{document}

\title[]{Sound tracks of government-released videos of unidentified anomalous phenomena reveal how the videos were recorded, copied, and processed}

\author*[1]{\fnm{Jacob} \sur{Haqq-Misra}}\email{jacob@bluemarblespace.org}
\author[2]{\fnm{Ravi} \sur{Kopparapu}}\email{ravikumar.kopparapu@nasa.gov}
\author[3]{\fnm{Omer} \sur{Eldadi}}\email{omer.eldadi@cfa.harvard.edu}
\author[1]{\fnm{Celia} \sur{Blanco}}\email{celia.blanco@bmsis.org}
\author[3]{\fnm{Alex} \sur{Delacroix}}\email{alex.delacroix@cfa.harvard.edu}
\author[4]{\fnm{Michael} \sur{Shermer}}\email{mshermer@skeptic.com}
\author[3]{\fnm{Abraham} \sur{Loeb}}\email{aloeb@cfa.harvard.edu}

\affil*[1]{\orgname{Blue Marble Space}, \orgaddress{\city{Seattle}, \state{WA}, \country{USA}}}
\affil[2]{\orgname{NASA Goddard Space Flight Center}, \orgaddress{\city{Greenbelt}, \state{MD}, \country{USA}}}
\affil[3]{\orgname{Galileo Project, Harvard University, 60 Garden Street}, \orgaddress{\city{Cambridge}, \state{MA}, \country{USA}}}
\affil[4]{\orgname{The Skeptics Society}, \orgaddress{\city{Santa Barbara}, \state{CA}, \country{USA}}}

\abstract{By November 2026 the U.S.\ Department of War's PURSUE program and the All-domain Anomaly Resolution Office (AARO) had released 186 video and audio records of unidentified anomalous phenomena (UAP), with little information about how each file was made. We analyzed the 36 sound tracks with the open-source mcDonald UAP Toolkit, which measures a sound's steady tones, highest frequency, and changes in level. At least four recordings from both PURSUE and AARO carry sound joined in 20-second pieces, with 0.7 milliseconds lost at each join. Two test video exports from Microsoft PowerPoint for Windows reproduce these marks down to the individual audio sample. The exports also repeat one video frame about every 3 seconds, as do 27 released videos, 26 of them silent. Three videos of a gunship's display carry the tones of a four-bladed propeller aircraft in flight, inconsistent with the six-bladed aircraft named in the published description. Three others reveal two 400-hertz power supplies, consistent with an aircraft with two generators. All silent tracks contain only zeros, which cannot show whether sound was removed. The released files are therefore not all original footage. Audio forensics alone may not identify UAP but can check a released record's integrity.}


\maketitle

\section{Introduction}\label{sec:intro}

Since May 2026, the U.S.\ Department of War has released government records of unidentified anomalous phenomena (UAP) through its PURSUE program (Presidential Unsealing and Reporting System for UAP Encounters)~\cite{PURSUE}. The All-domain Anomaly Resolution Office (AARO) has also published 34 videos with case resolutions~\cite{AARO}. Many of these are infrared or visible videos from sensors on military aircraft, and their on-screen data are often redacted. The released data rarely contain details about which aircraft carried the sensor, how the file was copied, and whether it was cut or processed.

A sound track records both what its microphone heard and evidence of processing done to the file afterward. Audio forensics can identify machines or aircraft near the microphone. It can also reveal electrical sources that hum at a steady frequency, such as the alternating current of the power grid (the mains), an aircraft's 400-Hz power supply, or the oscillator that times a digital circuit. Because each of these hums keeps consistent time, we call it a \emph{clock} (Supplementary Fig.~S1). Its frequency shows how fast the recording plays, and a sudden jump in its phase reveals where time was cut out or missing. The audio track also shows which encoders the file passed through. Of the 152 PURSUE video and audio records, 28 include sound tracks, as do 8 of the 34 AARO videos.

Each of these methods is an established technique in its own field. Accident investigators analyze the spectrum of a cockpit recording to determine engine speeds, gear tones, and other characteristics of the aircraft~\cite{NTSB2019}. In audio forensics, the clock-like hum of the electric mains can date a recording~\cite{Grigoras2005}, and a jump in its phase~\cite{NicolaldeRodriguez2010} or frequency~\cite{Esquef2014} can mark a cut. The hum can be detected even when it is faint~\cite{Hua2021,Hua2021b}. A helicopter's sound is conventionally detected by the ratio of its tail rotor's tone to its main rotor's sound~\cite{Akhtar2001}. Passive sonar likewise detects and classifies ships and submarines by their radiated noise, which includes discrete tones at the blade rate of their propellers~\cite{Urick1983,Zhufeng2022}. Rotating machinery makes tones at fixed multiples of its rotation rate, and each multiple is called the tone's order. Order tracking follows each tone by its order as the rotation speeds up or slows down, and it can do so from the sound alone~\cite{Pedersen2006}. Every lossy encoder also removes the sound above a certain frequency, called its band edge. Sound that stops below the edge of the last encoder has passed through an earlier, narrower stage. To our knowledge, these established methods have not been applied to the sound of the released UAP records.

Here we analyze the 36 released sound tracks with \texttt{mcdonald audio}, a command of the open-source mcDonald UAP Toolkit~\cite{mcdonald}. We find that at least four files, released by both PURSUE and AARO, passed through a post-processing step that cut their sound into pieces of exactly 20~s, and that the video export of Microsoft PowerPoint for Windows reproduces these marks to the sample in two tests. That export also shows each frame of the picture for 33~ms, so a video recorded at 29.97 frames per second repeats one frame about every 3~s. This 33-ms frame timing appears in the pictures of 27 released videos. The sound of three recordings of a gunship's display identifies a four-bladed propeller aircraft, not the six-bladed type named in their published description, and three other recordings carry the two 400-Hz power supplies of an aircraft with two generators. Other tracks reveal a channel filtered to below 4~kHz, a radio voice mixed into a recording, a picture converted to another frame rate, and a copy made from tape.

\section{Results}\label{sec:results}

Every measurement below is made through the audio encoding of the released files. We first report how the files were processed before release, and then what the sound reveals about where each recording was made. 

\subsection{Processing before release}\label{sec:res_processing}

\subsubsection{Sound cut into 20-second pieces as in a PowerPoint video export}\label{sec:res_pieces}

The sound of DOW-UAP-PR113 (1996) carries the hum of a power grid running at 60.011~Hz. A hum is also a set of tones at whole-number multiples of its frequency, called its harmonics, and this one is heard at its odd harmonics, the 3rd, 5th, 7th, 9th, and so on (180, 300, 420, and 540~Hz). Beside it are tones at multiples of 29.97~Hz, the frame rate of U.S.\ analog (NTSC) video. An aircraft's own power runs at 400~Hz rather than at a power grid's 60~Hz, so the grid hum and the video frame rate together indicate that the file is a copy made on the ground from a video tape. 

\begin{figure}[t]
\centering
\includegraphics{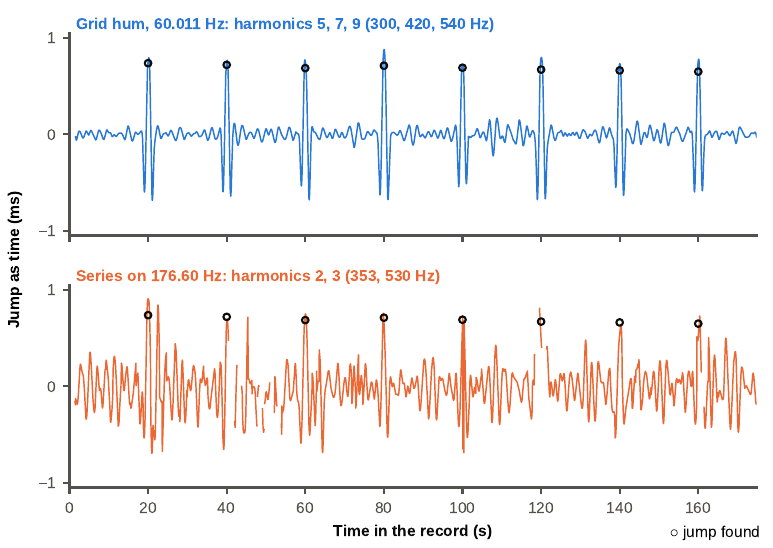}
\caption{Two unrelated sets of steady tones in the sound of DOW-UAP-PR113 jump together every 20~s, as they do in a video export from Microsoft PowerPoint for Windows. Panels show the jump in phase of (top)~the hum of the power grid at 60.011~Hz and (bottom)~a series of tones at multiples of 176.60~Hz.}
\label{fig:pr113}
\end{figure}

A steady tone keeps its phase through a quiet passage, but a cut that removes time makes the phase of every tone jump at once, each by an amount in proportion to its frequency (see Methods). In DOW-UAP-PR113 the grid hum jumps sharply at 8 instants (Fig.~\ref{fig:pr113}). These jumps occur on measurements of the 5th, 7th, and 9th harmonics (300, 420, and 540~Hz) as well as an unrelated series of tones at multiples of 176.60~Hz, measured on its 2nd and 3rd harmonics (353 and 530~Hz). Located from these jumps, the joins fall every $20.0000 \pm 0.0010$~s, counted from the file's first sample. A regularity this close would arise by chance with a probability of $2 \times 10^{-14}$. Each join lost 0.65--0.74~ms (median $0.688 \pm 0.013$~ms, or 33 samples at 48~kHz). Nothing in the picture marks these joins.

A post-processing step that handles sound in pieces can also leave a mark in the sound level at each join. Measured from the sound level alone, without any steady tone, the quiet channels of four files show such marks: DOW-UAP-PR36, DOW-UAP-PR44, DOW-UAP-PR113, and AARO's PR-002 (2024). The marks start at each file's first samples and recur every $19.9992924 \pm 0.0000029$~s, which corresponds to pieces of 20.000~s (960\,000 samples at 48~kHz) that each lost $33.96 \pm 0.14$ samples. The joins found from the steady tones of DOW-UAP-PR113 agree with this period within their larger error. No other analyzed channel of the 36 tracks shows such a period. A track that is silent, or too short to hold more than one join, cannot show a period, however, so four is a lower bound. These results indicate that the same post-processing step, or the same kind of tool, handled files released by both PURSUE and AARO.

The video export of Microsoft PowerPoint for Windows leaves the same marks. In the released files, each piece is 881\,969 samples long at a sample rate of 44.1~kHz, which is 31 samples, or 0.7~ms, short of 20~s, and the sound level follows one characteristic curve after every join. Three of us each placed a 150-s test video on a slide and exported the presentation as a video, with two versions of PowerPoint for Windows and one for Mac~\cite{MSPowerPointVideo} (see Methods). In both Windows exports, but not in the Mac export, the sound is at 44.1~kHz and is joined every 881\,969 samples, with the same curve after each join, and 31.00 samples are missing at each join after the first. All three pictures run at 30.303 frames per second, one frame every 33~ms, so the test video, recorded at 29.97 frames per second, repeats one frame in every 91, or one every 3.003~s (Supplementary Table~S7).

The released files carry two further marks of such an export. The first is an earlier encoding at 44.1~kHz. An encoder leaves faint tones at a spacing set by its sample rate, and the near-silence of DOW-UAP-PR36 carries the tones of two encodings and their sums, which indicates that it was encoded at 44.1~kHz and then again at the release's 48~kHz. DOW-UAP-PR39 (2020) carries the same two encodings, and at 5.8~s it is too short to hold a join. The second mark is in the picture. In DOW-UAP-PR113, one frame in about 90 repeats the frame before it, every 3.003~s, and this cadence continues through the joins in the sound without a break. DOW-UAP-PR42 (2020), a silent video, is released at 30.303 frames per second, the only one of the 181 released videos at this rate, and it repeats one frame in every 91 throughout its 293~s. Neither of these two marks is specific to PowerPoint, because other software can encode sound at 44.1~kHz or time its frames at 33~ms.

A search of all 181 released videos finds this frame timing in 27 of them (see Methods; Table~\ref{tab:clock33}). In 25, a frame repeats every 3.003~s, as in DOW-UAP-PR113 and DOW-UAP-PR42. In the other two, LLE-UAP-PR001 and LLE-UAP-PR002 (2023), a frame repeats every 3.300~s, as a picture recorded at 30 frames per second does with 33-ms frame timing. Both were filmed with a phone, and their published descriptions state that AARO digitally altered the footage by blurring part of it~\cite{PURSUE}. All of the 27 except DOW-UAP-PR113 are silent. None of 57 testable videos from outside the releases shows either cadence. A video that is short, nearly still, or full of other repeated frames cannot show a cadence, so 27 is a lower bound. The other three files with joins in their sound are of this kind. The shared frame timing indicates that videos from military sensors and from a phone passed through the same kind of step before release. Each of the 22 among them whose picture we examined for redaction is redacted, and 17 are from Tranche 2 (see Methods), so the step that redacted them could also have set the frame timing.

NASA-UAP-D009, an excerpt of Apollo 17 audio (1972), was also cut into pieces, but by a different post-processing step. Its jumps are found on its grid hum alone, every $19.98786 \pm 0.00022$~s, and they are offset from the start of the file, which indicates that the pieces were cut on the timeline of a longer recording. The pieces were $19.99993 \pm 0.00024$~s long, and each lost 12.07~ms. A fit this close to 20~s would occur by chance 0.5\,\% of the time.

In summary, these results indicate that at least four of the released files, and up to 27 or more, were placed in a presentation and exported from it as a video before release, or that they passed through other software that handles sound and picture in the same way. One released document describes such a presentation. The intelligence report DOW-UAP-D101 lists its one attachment as a ``PowerPoint containing six embedded videos of 8 September 2021 UAPs captured via AC-130''~\cite{d101report}. Six videos were released with this report, DOW-UAP-PR117 through DOW-UAP-PR122, but the PowerPoint presentation itself was not released. A video embedded in a presentation stays unchanged inside the file (see Methods). None of these six videos shows the joins or the frame timing; however, three are silent, the other three are too short to hold more than one join, and all six are phone recordings whose pictures already repeat frames. The report thus shows an instance of a PowerPoint presentation carrying UAP videos before their release. 

Using PowerPoint to export and/or redact videos inevitably compromises the scientific value of the videos as data. Exporting a slide as a video may be a routine office step, and it does not by itself indicate that the content of a recording was intentionally altered. Commercial software exists for redacting media without otherwise altering its integrity, and the toolkit's \texttt{mcdonald redact} command provides a free way to perform an ideal redaction. In both the commercial and free solutions, an ideal redaction changes nothing except the redaction box, preserving all other pixels, frame timings, and the sound (see Methods and Supplementary Information~2). Such standards of care are often required for court-admissible data. For matters of scientific interest or national security, such as UAP, preserving the integrity of the data is critical. 

\subsubsection{Evidence of conversion, mixing, or trimming}\label{sec:res_copies}

Four more released videos carry marks of a step taken between the recording and the release. In AARO's FLIR video~\cite{AARO}, a U.S.\ Navy forward-looking infrared video taken in November 2004 and released by the Department of Defense in 2020~\cite{DoD2020}, the picture was converted to another frame rate while the sound was left as it was. Compared with the public copy of this video that circulated in 2007~\cite{DoD2020}, the released sound is unchanged. It is 14.94~ms later and runs at the same rate to within 0.01~ms over 70~s. The released picture, however, consists of that copy's frames at 30 rather than 29.97 frames per second, with one frame repeated about every 1,001 frames (twice in the 76-s video). This is a routine conversion between two frame rates~\cite{FFmpegFilters,MediaConvertFrameRate}. It repeats frames to keep the running time constant, so the sound needs no change.

The other three videos show evidence of processing in the sound. In DOW-UAP-PR111 (2020), a radio voice was mixed into a recording that kept running. The background sound stops abruptly at 11.2~kHz, but the radio voice extends past it, and a test of these two band edges indicates two processing stages rather than one filter (see Methods). By the same test, the two band edges of AARO's Gimbal video, NASA-UAP-D010, and AARO's PR-017 each come from one filter. DOW-UAP-PR117 and DOW-UAP-PR118 (2021) were each cut from a longer recording, because they begin and end at their full sound level, without a fade.

\subsubsection{Silent tracks}\label{sec:res_silence}

All 150 silent tracks are exact digital zero (every sample is 0, with none of the faint noise of a quiet recording). Such a track cannot show whether a sound was removed. Of the released silent clips, DOW-UAP-PR123, DOW-UAP-PR124, and AARO's Al Taqaddum clip have an earlier public copy that carries sound. All earlier copies of DOW-UAP-PR051 are silent. A comparison of the two channels of each of these earlier copies indicates that it was recorded by two microphones rather than copied from a recorder. Their two channels agree below 160~Hz and lose that agreement by 1.1 to 2.3~kHz, as two microphones a short distance apart do in a room. 

In the earlier public copy of DOW-UAP-PR123 and DOW-UAP-PR124, filmed aboard the USS Omaha, the voices reached the microphones through the air, and so did the steady tones of a radar video from the same ship, posted by the same uploader. The published descriptions of DOW-UAP-PR123 and DOW-UAP-PR124 call each ``a secondary capture, recorded via a hand-held recording device, of an infrared sensor display''~\cite{PURSUE}, and their frames match the public copy exactly. Whatever sound the release removed from them was therefore the sound of the room. The Al Taqaddum copy holds two minutes of steady noise with no voice, whereas AARO's release is the aerostat sensor's own recording.

\subsection{The recording environment}\label{sec:res_env}

\subsubsection{A four-bladed C-130 in flight}\label{sec:res_gunship}

\begin{figure}[t]
\centering
\includegraphics{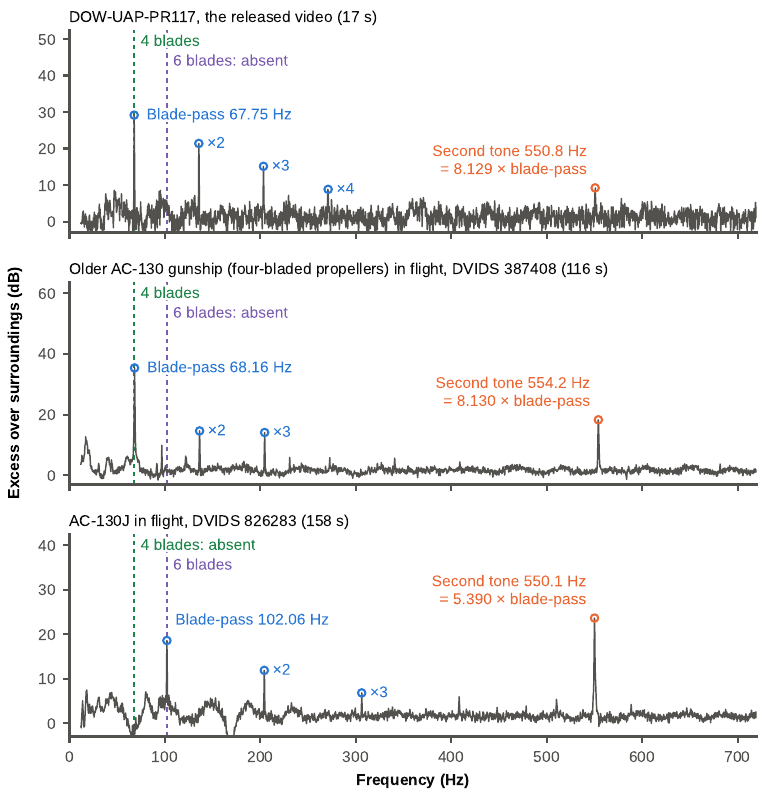}
\caption{The sound of DOW-UAP-PR117 is consistent with a four-bladed C-130, such as an older AC-130H/U/W gunship, rather than an AC-130J. Mean excess of (top)~the
sound track of DOW-UAP-PR117 over its 17~s; (middle)~an older AC-130 gunship with four-bladed propellers~\cite{dvids387408}; and (bottom)~an AC-130J recorded in its cabin in flight~\cite{dvids826283}.}
\label{fig:pr117}
\end{figure}

DOW-UAP-PR117,  DOW-UAP-PR118, and DOW-UAP-PR119 are phone recordings of an infrared display aboard a gunship over the Gulf of Oman in 2021. A propeller generates a tone based on the rate at which its blades pass, called the blade-pass frequency, and at its harmonics. A second tone from the same engine and gearbox keeps a fixed ratio to it, whatever the engine's speed or the aircraft's motion (see Methods). The sound of these recordings carries a blade-pass frequency of 67.75~Hz with its harmonics, and a second tone at 8.129 times that frequency (Fig.~\ref{fig:pr117}, top). This pair, at this speed, matches a C-130 with T56 engines and four-bladed propellers in flight, the type on which the older AC-130 gunships (the AC-130H, U, and W) were built. By contrast, the newer AC-130J has six-bladed propellers~\cite{EASAP087}. Both propellers turn at 1020 revolutions per minute~\cite{Lewicki1986,EASAP087}, so four blades pass 68 times a second while six blades pass 102 times a second~\cite{MILSTD810H}.

Figure~\ref{fig:pr117} compares DOW-UAP-PR117 with two gunships recorded in their own cabins in flight. An older AC-130H/U/W gunship with four-bladed propellers shows the same pattern as DOW-UAP-PR117, a blade-pass near 68~Hz with a second tone at 8.130 times it (Fig.~\ref{fig:pr117}, middle). A newer AC-130J shows its blade-pass at 102.06~Hz with a second tone at 5.390 times it, and no tone near 68~Hz (Fig.~\ref{fig:pr117}, bottom). Both types carry a second tone near 550~Hz, so that tone alone does not tell them apart, but the blade-pass that it pairs with does. DOW-UAP-PR117 carries no tone at 102~Hz, although the phone that recorded it, which passes the 67.75-Hz blade-pass clearly, would also have passed this higher one.

The description published with each of these videos calls it ``a secondary capture, recorded via a cellular device, of an infrared sensor display aboard a U.S.\ Special Operations Forces AC-130J Gunship''~\cite{pr117video}. The intelligence report released with these videos, DOW-UAP-D101, describes the aircraft only as an AC-130 gunship, without naming the model~\cite{d101report}. The sound thus conflicts with the model named in the published description, but not with the report. If the aircraft was a gunship, as both say, it was one of the older ones, such as the AC-130W~\cite{USAFAC130W}, in service in 2021~\cite{dvids846963}. The sound cannot tell the AC-130H, U, and W apart, or a gunship from another C-130 with the same engines and propellers.

\subsubsection{Three videos from an aircraft with two generators}\label{sec:res_power}

An aircraft's electrical power runs near 400~Hz~\cite{MILSTD704F}, and each supply acts as a clock. The published descriptions of DOW-UAP-PR106, DOW-UAP-PR107, and DOW-UAP-PR111 (2020) say only that each comes from an infrared sensor ``aboard a U.S.\ military platform''~\cite{PURSUE}. The sound tracks of all three carry the same two 400-Hz supplies, near 399.82 and 399.60~Hz, as an aircraft with two generators would. DOW-UAP-PR106 and DOW-UAP-PR111 share nine tones, where chance would give 0.3. This match indicates that the three videos, released as separate records, were recorded aboard the same aircraft or the same type of aircraft. 

The video of DOW-UAP-PR111 comes from an ATFLIR targeting pod~\cite{haqqmisra2026limits}, which is carried by the F/A-18~\cite{Uyeno2006}, an aircraft with two 400-Hz generators~\cite{MoirSeabridge2008}. The sound of all three videos is therefore consistent with an F/A-18. The second supply lies within 8 parts per million of $400/1.001$~Hz. Either it ran at that frequency, or the clips play 0.1\,\% slow. A recording is slowed by this factor of 1.001, sound and picture together, when it is converted from 30 frames per second to the NTSC rate of 29.97. No second clock in the recordings decides between the two. An aircraft's supply need not run at exactly 400~Hz: the standard allows 393 to 407~Hz~\cite{MILSTD704F}. AARO's FLIR video carries one supply, at 399.10~Hz. Finding only one supply rather than two in the audio track does not necessarily indicate a different type of aircraft, because a recording may not always capture both.

\subsubsection{Electronic interference in a sound filtered to below 4~kHz}\label{sec:res_clocks}

DOW-UAP-PR166 (2020) carries two series of evenly spaced tones, one at multiples of 19.608~Hz and one at multiples of 256.409~Hz. A propeller or a rotor also makes such a series, and an earlier version of the method identified the first as steadily rotating machinery, such as a propeller, rotor, fan, or pump. We find instead that both series are electronic clocks, the steady tones of oscillators that time digital circuits. Each is held more steadily than the propellers and rotors we measured, and each shows a mark that rotating machinery does not make (see Methods). 

\begin{figure}[t]
\centering
\includegraphics{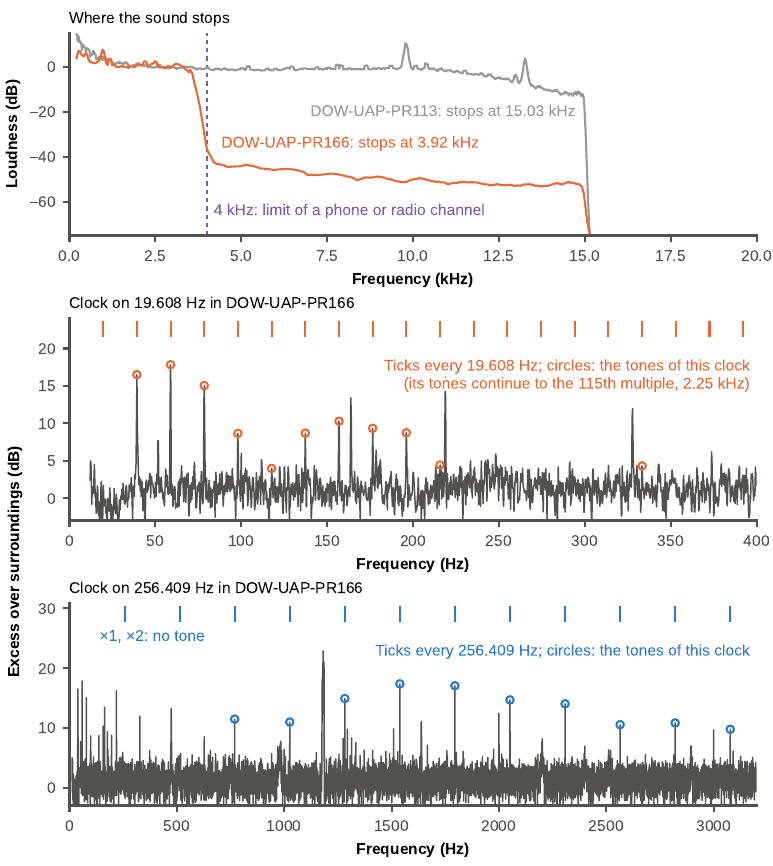}
\caption{The sound of DOW-UAP-PR166 carries interference from two electronic clocks and nothing above 3.92~kHz. (Top)~Loudness of the
sound at each frequency, relative to its loudness at 1--4~kHz, for DOW-UAP-PR166 and for DOW-UAP-PR113, a released track whose sound was not narrowed beforehand. Mean excess of the sound track of DOW-UAP-PR166 around (middle)~its clock on 19.608~Hz and (bottom)~its clock on 256.409~Hz. Unmarked tones have other sources.}
\label{fig:pr166}
\end{figure}

The method follows the 19.608-Hz series to its 115th multiple, at 2.25~kHz (Fig.~\ref{fig:pr166}, middle). The 256.409-Hz series begins at its third multiple, and its first two are missing (Fig.~\ref{fig:pr166}, bottom). The sound also stops abruptly at 3.92~kHz (Fig.~\ref{fig:pr166}, top), just under 4~kHz, the highest frequency that a channel sampling sound 8000 times a second can carry. A released track whose sound was not narrowed first continues instead to the release encoder's own limit near 15~kHz, as the sound of DOW-UAP-PR113 does in the same panel.

Together, these findings indicate that the steady tones of DOW-UAP-PR166 are electrical interference from the equipment that recorded or relayed the sound. The sound was also filtered to below 4~kHz before it reached the release's encoder, by a stage that sampled it 8000 times a second: a recorder's own sound channel, an intercom or radio link, or a later copy, which the sound cannot tell apart. 

The limit alone does not indicate that the sound was altered to obscure it. No speech is found in the track, and speech stays intelligible below 4~kHz. The sound identifies no engine, propeller, or rotor, so, unlike the gunship recordings, it reveals nothing about the aircraft that carried the camera. Identifying the two series as clocks also prevents a false identification: the 19.608-Hz series lies within the range of a UH-1Y helicopter's main-rotor blade-pass (19.53--19.91~Hz; Supplementary Table~S3), so it could otherwise have been interpreted as rotating machinery.

\subsubsection{Three videos recorded with two microphones}\label{sec:res_mics}

The two-channel comparison used on the earlier copies also shows which of the released tracks were recorded by two microphones. Of the 36 released tracks with sound, this comparison finds two microphones in three tracks, all of them filmed by a person rather than by a sensor. DOW-UAP-PR072 and AARO's PR-017 were filmed with a phone, and AARO's Flyby video by a pilot in the cockpit. Of the other 33 tracks, twenty carry one signal in both channels, three carry a signal in one channel or a different one in each, and ten carry two partly related signals (Supplementary Note on earlier copies with sound).

\section{Discussion}\label{sec:discussion}

The sound tracks of the released UAP videos hold a record of how the files were made that their pictures and descriptions do not. At least four recordings released by both PURSUE and AARO carry the joins of a video export from Microsoft PowerPoint for Windows, the pictures of 27 videos carry its 33-ms frame timing, and a released report lists a PowerPoint file with six embedded videos as its attachment~\cite{d101report}. These findings are consistent with videos that were placed in presentations and later exported for release, but they cannot show which software made the marks.

Such files are processed releases rather than original footage, which is important information for anyone who measures them. A sound processed in 20-s pieces is no longer one unbroken recording: the 0.7~ms missing at each join is too little to affect measurements made from the pictures, but enough to look like a cut to anyone who searches the sound for edits. A file exported from a presentation is also a new rendering of the recording rather than a copy of it. Its sound has been decoded and encoded again, and its picture has been drawn again as part of a slide, with the export's own 33-ms frame timing. A picture converted to another frame rate no longer carries the original frame timing: each repeated frame appears as a one-frame stop in motion measured from frame to frame.

A best practice for sensor operators who report UAP is therefore to include the raw video file, as the sensor recorded it, rather than a copy placed in a PowerPoint presentation or exported from one. Redaction does not require such a copy, because an ideal redaction changes only the hidden pixels (Supplementary Information~2).

Other released files are copies of copies: one was copied on the ground from video tape, one had its picture converted to another frame rate, and one passed through a channel limited to 4~kHz. Original footage, even redacted, is more reliable than such downstream copies. The tones in a sound track can also add context that the written record omits or redacts, or check what it states, as the propeller tones of the gunship recordings do for the aircraft named in their description.

The method also has limits. The frequency reference table (Supplementary Table~S3) identifies ten kinds of military aircraft in flight and nothing else. It cannot identify a jet, a civil aircraft, or an MQ-9. The MQ-9's rated propeller speed is published (1591~rpm, three blades)~\cite{GAASI2011}, but its engine controller sets the speed in flight~\cite{USAF2025MQ9}, and we found no published value or range for it. The second tone we measured is also a whole multiple of the blade-pass, which the method cannot tell from a harmonic. Many recordings remain unidentified, because a recording need not carry the second tone, and a C-130's second tone is often not heard on the flight deck. The gap of about 20~dB to an ideal detector cannot be closed by a method that is not told where to listen. Some questions cannot be answered from the files at all, such as whether the 399.60-Hz supply was slowed by a conversion and whether a silent track ever held a sound. The audio channels of the original recorders, an on-screen GPS time, or the native export frame rate of the videos could answer them.

None of these findings reveals what the objects in the videos are. The sound can, however, serve as an integrity check on a released record, because an analysis of an object's motion, size, or timing is limited by the reliability of the file it is made from. Naval sonar also finds the direction of a source from the time delays between the hydrophones of an array~\cite{Urick1983}. In the same way, a few synchronized microphones tens of meters apart at a ground observatory could give the direction of each sound, and with its Doppler curve, the track of a source that passes. The reading of the two channels already measures the phase of each tone between two microphones (Supplementary Note on earlier copies with sound), the quantity from which an array finds a direction. The method used in this study is open-source, so other analysts can rerun each reading on these files and on videos released in the future.

\section{Methods}\label{sec:methods}

The Supplementary Methods add the rules and constants that are left out here, for the readings on which the findings rest, and the toolkit's method notes~\cite{mcdonald} give every rule of \texttt{mcdonald audio}.

\subsection{Data}\label{sec:data}

Eight PURSUE tranches were published between 8 May and 20 November 2026~\cite{PURSUE}, and AARO's videos are those on its website~\cite{AARO}. We analyzed all 152 PURSUE video and audio records and all 34 AARO records. Every file carries AAC-LC sound (Advanced Audio Coding, low-complexity profile) at 48~kHz and 96~kb/s in two channels, encoded by AWS Elemental, as the handler tag in each file shows.

The method was developed and tested on recordings with a known answer (Supplementary Table~S1). We drew the recordings made aboard aircraft from the Defense Visual Information Distribution Service (DVIDS), which publishes public-domain video recorded aboard military aircraft. We measured the frequency ratios of each aircraft in Supplementary Table~S3 from reference clips recorded aboard that aircraft. Outdoor recordings used in development are from the Galileo Project's acoustic system at Argyle, Pennsylvania~\cite{Mead2023}. Public benchmarks provide cases for the mains~\cite{Hua2021,Hua2021b}, aircraft passing a microphone~\cite{DownwardNordby2023,REC139}, small drones~\cite{Strauss2018,DroneNoise,Miesikowska2025,Svanstrom2021,ARIS2026,D3Set2026}, gunshots~\cite{Kabealo2023}, and air-traffic speech~\cite{ZuluagaGomez2023,Kocour2021,Hofbauer2008,Smidl2019}. The test splits of most of these benchmarks were held back and read once with the final version. 

We also cut recordings from other DVIDS clips, of other units and dates, and labeled each from its clip's web page and keyframes without measuring the sound. They form the development and validation sets and a \emph{sealed} set, which was put aside for one final test. The sealed set holds 522 recordings from 363 clips and 347 shoots, where a shoot is one unit's filming within a day. It was sealed on 28 November 2026, with nothing measured in its sound except loudness and whether it held speech. No clip in it shares a shoot with any development, reference, or validation clip.

\subsection{Lines and the order of explanation}\label{sec:lines}

We decode the sound to one channel at 16~kHz and analyze it in Hann windows that are 4~s long and start every 2~s. In each
window, the level in decibels at each frequency is compared with its running median over 25~Hz on either side. We call
the difference the \emph{excess} (Supplementary Equation~S1), which lets a steady tone stand out regardless of the slope
of the noise beneath it. A \emph{line} is a local maximum of the excess at least 12~dB high, between 12 and 4000~Hz, at
the same frequency in at least half of the windows. A \emph{comb} is a set of lines at whole-number multiples of one frequency, its fundamental (Supplementary Fig.~S1). The method attributes each line to the first source that accounts for it, in the following order:
the codec's frames, the video's frame comb, power supplies, sidebands of a supply's harmonics, mains hum that wanders as
a tape's speed does, electronic clocks, and finally the combs of rotating machinery (Supplementary Table~S2).

\subsection{Encoders and band edges}\label{sec:encoder}

An AAC frame holds 1024 samples and an MP3 frame holds 1152, so near-silence carries lines at multiples of $f_s/1024$ (46.875~Hz at 48~kHz) or $f_s/1152$. Such a comb at a rate that does not match the file indicates an earlier encoding. Two encodings also mix to give lines at sums and differences of their frame rates. A lossy encoder removes the top of the band with a steep low-pass filter. We read the edge as the highest frequency above 3~kHz whose level is within 30~dB of the level at 1--4~kHz, and we call it a \emph{brick wall} where the level falls by 20~dB or more across it. The release's encoder cuts at 14.8--15.1~kHz. A wall more than 5\,\% lower indicates an earlier, narrower stage. A wall at 85--100\,\% of half of a common sample rate indicates that the sound was sampled at that rate, although a low-pass filter alone at the same frequency would leave the same edge. Where the loud passages of a record run past a wall at which its background stops, a test of the two spectra just above and below the lower edge decides between one filter and two stages (Supplementary Methods).

\subsection{Clocks}\label{sec:clocks}

We call a clock any steady tone whose frequency is set by a generator or an oscillator rather than by rotating machinery, such as the mains, an aircraft's power supply, the tones of the video's frame rate, or a digital circuit. The video's frame comb is fitted from its own first line, trying both the tagged rate and its NTSC counterpart. Power supplies are combs on the frequency of aircraft power or of the mains. Every aircraft power bus is reported against both 400~Hz and $400/1.001 = 399.600$~Hz, the slowing that a conversion to the NTSC frame rate imposes on a sound track. Each clock is measured again from up to three 30-s pieces, at 0.033-Hz resolution. Guards refuse a supply whose lines lie on a denser comb of a rotor or propeller. A digital circuit's comb differs from a propeller's in how steadily its lines are held. For each line above 500~Hz, we measure its \emph{steadiness}, the share of the sound energy within 0.07\,\% of the line that lies inside the main lobe of one steady tone, and a comb is \emph{held} when the median steadiness over its lines is 0.45 or more. Propellers and rotors in the DVIDS cabin recordings give 0.13--0.28, and the electronic clocks in the released tracks give 0.54--0.96 (Supplementary Fig.~S2). Synchrophased propellers, whose speeds and phases are matched across engines, hold their harmonics almost as narrowly. A held comb is therefore an \emph{electronic clock} only when it also shows a mark that rotating machinery does not make: its lowest harmonics missing while higher ones stand, odd harmonics only, a comb held to its 40th harmonic or beyond, or a fundamental nearer a round clock ($C/n$ for $C = 10\,000$ or $32\,768$~Hz and a whole number $n$) than chance would place it in 1\,\% of cases.

\subsection{Steps in a clock's phase}\label{sec:steps}

A cut that removes time from a recording makes the phase of every steady line jump at once, each by an amount in
proportion to its frequency (Supplementary Equation~S2), which is the basis of phase-based edit detection on the
mains~\cite{NicolaldeRodriguez2010}. The \emph{carriers} are the harmonics below 1.2~kHz of every clock found, each
demodulated to its phase. At each instant, straight lines fitted to a carrier's phase over 1~s on either side give its
jump and the error of that jump. The method searches for the one amount of time removed that best explains the jumps of
all the carriers, and it measures how much that step improves the fit over no step (Supplementary Equation~S3). A step
is called where the improvement reaches six standard errors on two or more carriers and also stands well above the same
search at the record's own instants away from any step. A step seen by two independent sources is a \emph{timing} step. Each step is then placed on its carriers' phase in 10-ms blocks,
and where three or more steps share one period, the method reports ``pieces joined'' if that period's chance probability
is below 0.001. A muted passage with no time lost is not called a step.

A sound processed in pieces can also mark each join in its level. A \emph{drop} is an abrupt fall of 12~dB below the
preceding 20~ms that recovers within 40~ms. The intervals between drops vote for periods of a second or more, and a
period is accepted where its chance probability, at the channel's own rate of drops, is below 0.001 and no more than
1\,\% of 199 records with as many drops at random instants do as well. A channel with more than two drops a second, as in
speech or music, is not analyzed.

\subsection{Reproducing the joins}\label{sec:repro}

We read the mark after each join from the quiet channel of DOW-UAP-PR36, DOW-UAP-PR44, and PR-002, which holds a steady offset. An AAC frame decoded without the frame before it follows a curve set by the encoder's window. At the 24 joins of the three files, the curve of a sine window fits to within 1.4--3.6\,\% of the level and that of a Kaiser--Bessel-derived window 3 to 8 times worse, and the joins fall alternately on a frame boundary and in the middle of a 1024-sample frame, as pieces of 960\,000 samples must. The sound was therefore AAC at 48~kHz before it was cut, and each piece was decoded afresh. A straight line through the joins of DOW-UAP-PR44 gives pieces of $881\,969.01 \pm 0.02$ samples at 44.1~kHz, 31 short of 20~s, as a converter between sample rates leaves them when its last samples are not written. Seeking a new position every 20~s, decoding each piece without the frame before it, converting it to 44.1~kHz without flushing the converter, and joining the pieces end to end reproduces both marks (Supplementary Note on reproducing the joins; Supplementary Table~S8).

For the test of PowerPoint, we made a 150-s video at 29.97 frames per second whose sound holds a steady offset in one channel and noise with a 1-kHz tone in the other, encoded as AAC at 48~kHz. Three of us (C.B., O.E., and R.K.) each placed it on the single slide of a new presentation, set it to start automatically, and exported the presentation as a video at 1080p, with Microsoft Office LTSC Professional Plus 2024 and PowerPoint for Microsoft 365 (version 2611), both for Windows, and PowerPoint for Mac (version 16.115.3), respectively. The video embedded in each saved presentation has the same checksum as the test video. We located each export's joins from the dips in its steady channel and measured the sound lost at each by cross-correlating 1-s windows of the noise channel with the test video's sound. The two Windows versions differ only at the first join, which loses 31 samples in the export from PowerPoint for Microsoft 365, as in the released files, and one frame of sound (21~ms) in the export from Office LTSC 2024 (Supplementary Table~S7). The Mac export's sound matches the test video's at a constant delay of 2112 samples, with nothing lost.

To search the released videos for this frame timing, we counted a frame as a repeat when its mean absolute difference from the frame before it, at 192 by 108 pixels, was below 0.3 of the median of the six differences on either side, and tested two periods in all 181 videos and the three exports. A picture of 29.97 frames per second with 33-ms frame timing repeats a frame every 3.003~s, and a picture of 30 frames per second every 3.300~s. For each period $P$, we computed the Rayleigh statistic of the $N$ repeated frames at times $t_k$, $z = |\sum_k \exp(2\pi i\, t_k / P)|^2 / N$, taking the largest value within 0.5\,\% of $P$. The statistic places each repeat on a cycle of length $P$ and measures how closely the repeats line up on it. If every repeat falls at the same point of the cycle, $z = N$. If the repeats fall at random times, $z$ is about 1, and a value of 15 or more has a chance of about $e^{-15} \approx 3 \times 10^{-7}$ at one period. Repeats in a real video need not fall at random, however, and repeats that bunch together in time can raise $z$ at every period. We therefore computed the same statistic at up to 60 control periods between 0.55 and 1.9 times $P$ that are not near a multiple or a fraction of it. A video shows the frame timing where $z$ is at least 15 and at least twice the largest control, so that its repeats line up at $P$ far better than at periods unrelated to it. In the 27 videos that show the frame timing, $z$ is 16--98 and 2.5 to 35 times the largest control (Table~\ref{tab:clock33}). Of the 181 videos, 17 are shorter than 300 frames and 28 have fewer than 8 repeated frames, and these cannot show a cadence. As known answers, all three exports show the frame timing, as exported and after conversion to 30 frames per second. 

The search can find only a picture recorded at fewer frames per second than the export's 30.303: the two exports of the 60-frame-per-second flyer described below skip frames instead and show no repeated frame, so a released video at 30.3 frames per second without repeats may still be an export. As a null set, we used the 88 videos of the field set that are stored as MP4 files: UAP videos from outside the releases, most of them copies from video-sharing sites, whose processing differs from that of the released videos. Of these, 57 had enough repeated frames to test, and none shows either cadence (Table~\ref{tab:clock33}), which limits the rate of false detections in such videos to about 5\,\% (one-sided, at 95\,\% confidence). The count of 27 depends on the thresholds. With $z$ of at least 20 and three times the largest control, 20 videos show the frame timing, and with $z$ of at least 12 and twice the largest control, 30 do; no video of the field set passes at any of these thresholds. The two weakest detections, DOW-UAP-PR099 ($z = 16.2$, 2.5 times the largest control) and Middle East Red Balloon 2024 ($z = 16.4$, 2.6 times), lie close to the thresholds. Among the videos just below them are DOW-UAP-PR078 ($z = 14.5$, 5.2 times), released as part 2 of 2 beside DOW-UAP-PR077, which shows the frame timing, and DOW-UAP-PR054 ($z = 27.3$, 1.8 times; Supplementary Information). Of the 136 videos that can be tested, 51 are from Tranche 2, and 17 of these show the frame timing, against 10 of the other 85 (Fisher's exact test, $p = 0.004$). For 88 of the 136, we had recorded whether the picture carries redaction boxes. The frame timing is found in 22 of the 77 that do and in none of the 11 that do not ($p = 0.06$), but 9 of those 11 are recordings made with a phone or hand-held camera, whose pictures repeat frames for other reasons, so this comparison cannot separate redaction from the kind of recording.

\begin{table*}[t]
\caption{The 27 released videos whose picture shows 33-ms frame timing, a mark that a video export from Microsoft PowerPoint leaves, as could other software. All of the videos are silent except DOW-UAP-PR113.}
\label{tab:clock33}
\centering
\footnotesize
\setlength{\tabcolsep}{5pt}
\begin{tabular}{@{}llrrrrr@{}}
\toprule
Record & Source & Frames & Repeats & $z$ & Control & Period (s) \\
\midrule
DOW-UAP-PR27 & Tranche 1 & 8920 & 115 & 34.4 & 10.5 & 3.004 \\
DOW-UAP-PR42 & Tranche 1 & 8884 & 256 & 35.8 & 8.5 & 3.008 \\
DOW-UAP-PR48 & Tranche 1 & 2981 & 65 & 24.4 & 2.5 & 3.002 \\
DOW-UAP-PR056 & Tranche 2 & 6363 & 151 & 21.4 & 4.7 & 3.003 \\
DOW-UAP-PR060 & Tranche 2 & 8712 & 210 & 51.5 & 6.0 & 3.005 \\
DOW-UAP-PR061 & Tranche 2 & 8591 & 199 & 39.3 & 2.0 & 3.003 \\
DOW-UAP-PR062 & Tranche 2 & 8687 & 177 & 46.7 & 3.4 & 3.004 \\
DOW-UAP-PR063 & Tranche 2 & 8678 & 232 & 33.2 & 3.4 & 3.006 \\
DOW-UAP-PR067 & Tranche 2 & 8712 & 388 & 36.6 & 3.8 & 3.000 \\
DOW-UAP-PR076 & Tranche 2 & 8921 & 193 & 21.7 & 6.5 & 3.005 \\
DOW-UAP-PR077 & Tranche 2 & 8967 & 249 & 31.7 & 2.4 & 3.003 \\
DOW-UAP-PR079 & Tranche 2 & 7217 & 408 & 26.7 & 7.8 & 3.007 \\
DOW-UAP-PR082 & Tranche 2 & 8912 & 341 & 18.8 & 4.4 & 2.996 \\
DOW-UAP-PR085 & Tranche 2 & 8525 & 244 & 49.4 & 3.7 & 2.999 \\
DOW-UAP-PR088 & Tranche 2 & 8964 & 267 & 23.9 & 6.7 & 3.002 \\
DOW-UAP-PR089 & Tranche 2 & 8955 & 267 & 18.4 & 4.8 & 3.008 \\
DOW-UAP-PR092 & Tranche 2 & 8784 & 159 & 18.3 & 4.9 & 3.003 \\
DOW-UAP-PR095 & Tranche 2 & 8655 & 268 & 40.4 & 6.6 & 3.005 \\
DOW-UAP-PR097 & Tranche 2 & 8982 & 269 & 50.9 & 13.8 & 3.001 \\
DOW-UAP-PR099 & Tranche 2 & 8742 & 400 & 16.2 & 6.4 & 3.004 \\
DOW-UAP-PR105 & Tranche 4 & 8986 & 314 & 22.0 & 5.6 & 3.003 \\
DOW-UAP-PR113 & Tranche 4 & 5291 & 77 & 16.8 & 4.6 & 3.005 \\
LLE-UAP-PR001 & Tranche 6 & 2399 & 23 & 16.8 & 2.2 & 3.312 \\
LLE-UAP-PR002 & Tranche 6 & 27005 & 113 & 98.3 & 2.8 & 3.300 \\
Middle East Red Balloon 2024 & AARO & 2886 & 132 & 16.4 & 6.4 & 3.007 \\
PR-003 & AARO & 8942 & 118 & 64.8 & 3.2 & 3.005 \\
PR-010 & AARO & 14304 & 349 & 47.8 & 3.8 & 3.003 \\
\bottomrule
\end{tabular}
\end{table*}

\subsection{Ideal redaction}\label{sec:redact}

We redacted two files with \texttt{mcdonald redact}, a command of the same toolkit~\cite{mcdonald}. It fills each box with black in every plane of the picture, encodes the frames again losslessly at their own times, and copies the sound and every other stream unchanged. To silence a span of sound, it replaces only the AAC frames that carry it, each with a silent frame of the same size. Its check decodes the redacted file and the original and compares the time of every frame, every pixel outside the boxes, and the sound's coded frames and samples. On flyer~1 of the Galileo Project's infrared camera, at 60 frames per second~\cite{PR135data}, we drew a box over the text bar, a fixed element of the kind that the released videos redact. Every pixel outside the box was kept, and all 1705 frames kept their times. On the PowerPoint test video, every pixel outside a box, all 4495 frames, and all 7033 AAC frames were kept. Muting 30--31~s replaced 49 AAC frames and changed no sample outside 29.97--31.04~s. Two of us (C.B. and R.K.) also placed the flyer on a slide, drew a black box over its text bar, and exported the slide with Office LTSC 2024 for Windows and with PowerPoint for Mac. Both exports burned the box into every frame, carried no sound track, and showed about half of the flyer's frames: 462 and 458 of the 916 recorded while the bird is in view. Matching each frame of the exports to the recorded frames shows that the exports from PowerPoint for Microsoft 365 and for Mac also lost frames at irregular times, each after a frame held for an extra 33~ms: 11 and 12 of the test video's 4495, and 4 of the flyer's on the Mac. The export from Office LTSC 2024 lost none.

\subsection{Aircraft by their geared tones}\label{sec:aircraft}

A propeller with $b$ blades turning at $N$ revolutions per minute makes a blade-pass tone at $bN/60$ and its harmonics. A
comb alone cannot identify an aircraft, since four blades at speed $N$ sound like six at $2N/3$, and an MQ-9
heard from the ground sweeps through 67--76~Hz with Doppler shift, across the 68~Hz of a T56 C-130. The method therefore
identifies an aircraft only when a second tone, at a fixed ratio $R$ to the blade-pass, is heard with the comb. Both
come from one engine and gearbox, so their ratio does not change with the engine's speed, and a moving source multiplies
every frequency it emits by one Doppler factor, so the ratio does not change with its motion either. The comb must also
lie within the range of speed measured in flight, so a match also indicates flight. Supplementary Table~S3 lists the twelve entries for ten kinds of aircraft: the C-130, C-130J, H-60, CH-47, MV-22, C-2A, UH-1Y, CH-53E, UH-1N, and T-6. On the C-130, the second tone lies at 2.4015 times the T56 engine's own shaft
rate~\cite{Lewicki1986}, where a nine-piston hydraulic pump on a geared pad would put a tone. The T-6's tone was predicted
from its engine's data sheet~\cite{FAAE26NE} at $14.990/4 = 3.7476$ times the blade-pass before it was found at
3.7467--3.7481. For helicopters, the ratio of the tail rotor's tone to the main rotor's is the conventional feature
for detecting their sound~\cite{Akhtar2001}, and here it also identifies the type.

The method reads the pair of tones in five ways, each with its own threshold. It reads the pair from the lines and by a targeted search that sums each entry's harmonics over the record and scores them against 2500 other fundamentals. A rotor's speed wanders by 0.1--0.5\,\% within a record, so the method also follows that speed from the rotor's own comb and reads the second tone at a fixed multiple of it, which is order tracking from the sound alone~\cite{Pedersen2006}. Finally, it counts a helicopter's other geared tones together, and it sums a tone window by window before any threshold. Each of the method's guards was added after a false identification. The guards refuse a comb that belongs to another source, a codec's frame rate, or a match to two overlapping entries. Phones change levels but not frequencies. The low cut of a phone, which costs the rotorcraft most, is read from the record's own floor. The Supplementary Methods give the main thresholds of each path, and the toolkit's method notes~\cite{mcdonald} give every constant and guard.

\subsection{Other readings}\label{sec:other}

For a record not made aboard an aircraft, the method also looks for an aircraft passing a microphone by fitting the Doppler curve of a straight pass~\cite{Ferguson1992} to all of the pass's sweeping tones together. It looks for small multirotor drones by their wandering combs, followed in the manner of the Viterbi algorithm~\cite{Viterbi1967}, and for impulses and bursts. In the released tracks, these readings found no passing aircraft, no multirotor, and no gunfire. As an option, it transcribes speech with Whisper~\cite{Radford2023} through faster-whisper~\cite{fasterwhisper} behind the Silero voice activity detector~\cite{silero}. Because that detector does not hear a quiet voice, a quiet record is also read with its level raised, a reading added after the sealed tests. The toolkit's method notes~\cite{mcdonald} give the rules of these readings, and the data package holds their results on public benchmarks (see Data availability). 

Every reading but one takes the two channels mixed into one. The reading of the two channels compares them by their magnitude-squared coherence in sixth-octave bands. One signal copied to both channels keeps a coherence near 1 at every frequency, and two unrelated signals, one in each channel, keep a coherence near 0. Two microphones a short distance apart in a room agree at low frequencies and lose that agreement toward the first zero of $\mathrm{sinc}^2(2\pi f d/c)$, near $c/2d$ for a spacing $d$ and the speed of sound $c$~\cite{Cook1955}. For two microphones, the reading also fits the spacing, reads from the phase between the channels whether each steady tone came through the air or from inside the recorder, and finds stretches of one signal mixed in. It was added after the sealed tests and tested once on its own known-answer set (Supplementary Note on earlier copies with sound).

\subsection{Validation}\label{sec:validation}

In the final round of development, we improved the method on development data only and merged the changes in integration rounds, each run on every study. A change was kept only where it produced no new wrong or false reading on any development set. The validation sets were read after each integration only to check it. The final version, commit 606a883, was frozen on 29 November 2026. Every test compares it with the previous version, commit 9c3653c, so that each improvement is a paired difference on the same recordings. The protocol, the test harness, the hashes of both versions, the sealed set's checksum, a co-presence annotation, and the mixing plan were sealed on 29 November 2026 at 17:31~EST, before any sealed recording, benchmark test split, or outside clip was analyzed.

The sealed recordings were analyzed alone and mixed into the released tracks. In the mixing test, each recording was mixed into 7 of the 35 released tracks with more than 3~s of sound, at eleven levels of its power over the track's, from $-36$ to $+24$~dB, and alone. Each mix passed through three capture chains: the release's encoding, a narrowband phone, and a smartphone capture. An ideal detector, given each recording alone, marks the level that a method that knew where to listen could reach. Under strict scoring, a recording's own label is its only correct identification. Since some recordings were made aboard tankers refueling helicopters in frame, we read each clip's web page text before the seal, without its sound, for other aircraft that it says are present. An identification of such a co-present aircraft is scored as neither correct nor wrong, and we report both scores. Paired differences on the sealed set analyzed alone are tested with the exact McNemar test~\cite{McNemar1947}, and intervals are 95\,\% intervals from 2000 bootstrap draws that resample whole clips and whole tracks. 

The two-microphone test was added later, after validation and scoring completed. Adding it changed no other result. Its own test used 152 recordings and three phone clips, labeled from how each was made by a separate Claude agent that never saw the code. They were read once and scored by a protocol fixed before the reading.

\subsection{Reliability}\label{sec:reliability}

Each reading was tested on recordings with a known answer before it was applied to the released tracks
(Table~\ref{tab:validation}), and the aircraft readings were tested once on the sealed set. Read alone, the final version identified 170 of the 289 recordings of the ten kinds of aircraft in its table, against
127 for the previous version (exact McNemar $p = 2.6 \times 10^{-12}$). It identified no aircraft in any of the other 233 recordings, which hold 59 kinds of aircraft that are not in its table, such as small drones, MQ-9s, MH-65 helicopters, and jets.
Its only incorrect identifications were of H-60 helicopters on two recordings made aboard tankers that were refueling
H-60s visible in frame. Mixed into the released tracks, half of the recordings identified alone were still identified
6.0~dB below the level of the track, while an ideal detector that is told where the tones lie did so at $-26.0$~dB
(Supplementary Table~S4). In the mixes, other aircraft were identified in 0.1\,\% of readings, and the few new wrong identifications are listed in the
Supplementary Note on the test results. The readings of a file's history were tested by planting clocks, encodings, cuts,
and chunk processing in the released tracks, and the mains by a public benchmark with the grid frequency logged.
The data package holds the results of the other readings on their public benchmarks.

\begin{table*}[t]
\caption{Tests of each reading on recordings with a known answer. Counts are of recordings, channels, or runs, as
the Supplementary Information describes them; intervals are exact 95\,\% binomial intervals.
``Found where present'' counts the known cases found, and ``found where absent'' the cases without the mark that were
read as having it.}
\label{tab:validation}
\centering
\footnotesize
\setlength{\tabcolsep}{4pt}
\renewcommand{\arraystretch}{1.25}
\begin{tabular}{@{}P{0.15\textwidth}P{0.29\textwidth}P{0.26\textwidth}P{0.22\textwidth}@{}}
\toprule
Reading & Known answers & Found where present & Found where absent \\
\midrule
Pieces joined, from the level & Chunk processing planted in the released tracks; 576 channels of 2091 development files, 1000 records with random drops, and 593 outdoor pieces, none with joins & 19 of 25 channels with 13-ms fade-ins, 76\,\% (55--91\,\%); 5 of 25 with fade-ins alternating 2.5 and 13\,ms, 20\,\% (7--41\,\%) & 0 of 576 (0--0.6\,\%); 0 of 1000 (0--0.4\,\%); 0 of 593 (0--0.6\,\%) \\
Steps in a clock's phase & Cuts and muted passages planted in the released tracks & Cuts of three times the smallest step a track can show: 11 of 20 runs, 55\,\% (32--77\,\%) & Mutes: 0 of 38 (0--9.3\,\%) \\
33-ms frame timing & The three PowerPoint exports, as exported and converted to 30 frames per second; 57 testable videos of the field set & All three exports, in both forms & 0 of 57 (0--6.3\,\%) \\
Earlier encoding & Planted where a track's sound reaches the release's brick wall & 8 to 10 of 10 runs for each plant & -- \\
Electronic clock & Electronic combs and wandering propeller tones planted at 24\,dB & 59 of 70 runs, 84\,\% (74--92\,\%) & Wandering propeller called electronic: 0 of 70 (0--5.1\,\%) \\
Mains, found and dated & ENF-WHU: 130 recordings with the grid frequency logged; 50 files without mains hum & Found: 98 of 130, 75\,\% (67--82\,\%); dated within 5\,s: 115 of 130, 88\,\% (82--93\,\%) & 0 of 50 (0--7.1\,\%) \\
Aircraft, read alone & Sealed set: 289 recordings of the ten kinds of aircraft in the table, and 233 of 59 other kinds & 170 of 289, 59\,\% (53--65\,\%) & 0 of 233 (0--1.6\,\%); of the 289, 2 named an H-60 that was in frame \\
Aircraft, in mixes & Sealed recordings mixed into 7 released tracks each, at $-36$ to $+24$\,dB, through three capture chains & Half of those found alone still found at $-6.0$\,dB (ideal detector, $-26.0$\,dB) & Another aircraft in 0.1\,\% of readings \\
Two microphones & Built without seeing the code: 72 microphone pairs under 50\,cm apart, and 78 recordings not made by two microphones & 15 of 72 as AAC, 21\,\% (12--32\,\%); 15 of 17 pairs out of the wind & 0 of 78 (0--4.6\,\%) \\
\bottomrule
\end{tabular}
\end{table*}

\subsection{Use of a large language model}\label{sec:llm}

The analysis code, the figures, and drafts of the text were developed with Claude (Anthropic), a large language model. Separate Claude agents built and labeled the known-answer recordings of the two-microphone test without seeing the code, and made the co-presence annotation from the text of each clip's label and web page alone.

\backmatter

\bmhead{Data availability}

The Zenodo package (\url{https://doi.org/10.5281/zenodo.24983820}) holds copies of the U.S. government recordings that we analyzed. It holds the sound of
all 152 PURSUE and 34 AARO records and of the four federal releases among the outside videos, each copied out of its
file unchanged so that it decodes to the same samples as the original, and the sound of the 996 DVIDS recordings of
aircraft as we analyzed it. It also holds the original files of the 22 PURSUE and AARO records discussed here. Each
file is listed with its source address and checksum, and every original is public at war.gov/UFO, aaro.mil, or
dvidshub.net. The package also holds
the sealed protocol, the hashes of both versions of the code, the sealed set's list, the co-presence annotation, the
mixing plan, the scripts, every result presented here, and the results of the other readings on the public benchmarks. For the PowerPoint test, the package holds the test video, the
three presentations, and the three exported videos. With the permission of the Galileo Project, it also holds the Argyle recordings that we analyzed, with the ADS-B logs and the tables of aircraft passes against which they were checked. Other outside videos are cited by web address and checksum rather than redistributed.

\bmhead{Code availability}

The method is \texttt{mcdonald audio} in the open-source mcDonald UAP Toolkit~\cite{mcdonald}, version 0.6.2. The redaction in Methods is the toolkit's \texttt{mcdonald redact}.

\bibliography{refs}

\bmhead{Acknowledgements}
We thank Sarah Little of the Galileo Project for the Argyle microphone's details.

\bmhead{Author contributions}
J.H.M. conceived the study, developed the method, performed the analysis, and wrote the manuscript. O.E., C.B., and R.K. ran the PowerPoint export tests. A.D. provided the details of the Argyle microphone. R.K., O.E., C.B., A.D., M.S., and A.L. contributed to the manuscript. All authors reviewed the manuscript.

\bmhead{Funding}
J.H.M. acknowledges support from Emergent Ventures at the Mercatus Center.

\bmhead{Competing interests}
J.H.M., R.K., O.E., M.S., and A.L. are unpaid members of the UAP Science Advisory Council. J.H.M. maintains the open-source mcDonald UAP
Toolkit, of which the method is part. The authors declare no financial competing interests.

\end{document}


\maketitle

This Supplementary Information adds to the Methods of the main text for \texttt{mcdonald audio}, a command of the
open-source mcDonald UAP Toolkit for videos of unidentified anomalous phenomena (UAP)~\cite{mcdonald}, as it stands at
commit 606a883, a fixed version in the toolkit's Git history. 

\begin{figure}[!ht]
\centering
\includegraphics{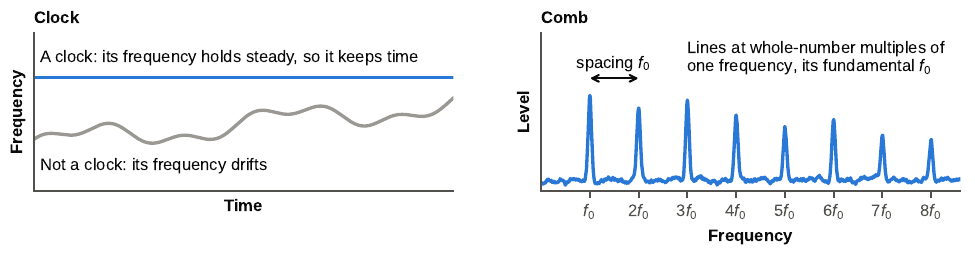}
\caption{Illustration of a clock and a comb.}
\label{fig:clockcomb}
\end{figure}

The terms are defined as used in the main text: a \emph{clock} is a steady
tone whose frequency keeps time, such as the hum of the mains (the electric power grid), an aircraft's power supply,
the tones of the video's frame rate, or a digital circuit's oscillator, and a \emph{comb} is a family of lines at whole-number
multiples of one frequency, its fundamental (Supplementary Fig.~\ref{fig:clockcomb}).

\section*{Supplementary Methods}

\subsection*{The recordings}\label{sec:material}

Supplementary Table~\ref{tab:data} lists every set of recordings and its use. We set or changed rules only on a
\emph{development} set. We read a \emph{validation} set after each change to check it, but never used it for tuning. We
read a \emph{test} set only once, with the final version of the code, under a protocol fixed beforehand.

\begin{table*}[t]
\caption{The recordings used in this study. T1--T4 are the sealed tests.}
\label{tab:data}
\centering
\small
\begin{tabular}{@{}P{0.24\textwidth}P{0.43\textwidth}P{0.27\textwidth}@{}}
\toprule
Set & Contents & Use \\
\midrule
PURSUE and AARO tracks \cite{PURSUE,AARO} & 36 tracks with sound; the 35 longer than 3\,s are the background noise of the mixing test & Development; the corpus \\
\addlinespace
DVIDS reference clips & Cabin recordings of each table entry in flight & Development (the aircraft table) \\
\addlinespace
Five spent sets of cabin spans & Held out or kept open in earlier rounds (2026-11-22 to 2026-11-25) & Development \\
\addlinespace
Two validation sets & 151 and 64 cabin spans (87 and 45 of table aircraft) & Validation, alone and mixed \\
\addlinespace
Sealed set & 522 spans of 363 DVIDS clips from 347 shoots: 289 of the table's aircraft, 233 of 59 other kinds & Test T1 (alone), T2 (mixed) \\
\addlinespace
Decoys & Three synthetic and three real recordings of no table aircraft in flight & Development \\
\addlinespace
Argyle outdoor microphone \cite{Mead2023} & 593 ten-minute pieces of 100 live hours & Development \\
\addlinespace
ENF-WHU \cite{Hua2021,Hua2021b} & 130 recordings with the grid frequency logged, and 50 files without mains hum (10 recordings and 40 crops of them) & Development; reread \\
\addlinespace
AeroSonicDB \cite{DownwardNordby2023} & Training folds, 1479 clips; test fold, 99 aircraft passing and 317 background clips & Development; test T3 \\
\addlinespace
Benchmarks of the other readings (main Methods) & An aircraft pass over 231 microphones, a quadrotor with its rotor speeds logged, multirotors heard from the ground, gunshots, and air-traffic speech & Development; test T3 (data package) \\
\addlinespace
Field set & 94 outside UAP videos (80 with sound), in three roles & Test T4 \\
\bottomrule
\end{tabular}
\end{table*}

\emph{The released tracks and the recordings made aboard aircraft.} The main Methods describe the released tracks of
the PURSUE program and of the All-domain Anomaly Resolution Office (AARO), their encoding, and how the recordings made
aboard aircraft were gathered from the Defense Visual Information Distribution Service (DVIDS) and sealed. Here a
\emph{span} is a stretch of a DVIDS clip, labeled from its clip's web page and keyframes without measuring the sound,
which the main text calls a recording, and a \textit{shoot} is one unit's filming within a day. The sealed set's 233 spans of other kinds of aircraft include 22 multirotors,
16 MQ-9s heard from the ground, 33 MH-65 helicopters, and many jets.

\emph{Outdoor recordings.} The Galileo Project's acoustic system~\cite{Mead2023} records a GRAS 41AC-3 microphone. At the Argyle, Pennsylvania site, the microphone is mounted 3.35\,m above the ground on a tower. These recordings test for false detections in sound that has passed through no aircraft cabin and no release encoding.

\emph{The field set.} We gathered 94 UAP videos from outside the releases. We measured nothing in them except their
metadata and whether each track is silent, and we froze the set on 27 November 2026, before any tool analyzed it. The
clips have three roles. Thirty are versions of 13 PURSUE and AARO videos that others posted on YouTube, X, and
elsewhere, so some of these videos appear in more than one clip. Fifty-two show 35 events resolved by evidence that
does not depend on the sound, and 32 show 23 unresolved cases; here too, some events appear in more than one clip. A
clip can hold two roles, such as a version of an AARO video that AARO has resolved, so these counts sum to more than 94. We cite the clips by web address and checksum. Four of
them are U.S. government releases, three U.S. Navy files of 2020 and one DVIDS clip, and the data package holds a
copy of their sound.

\subsection*{The order of explanation}\label{sec:method}

The \texttt{mcdonald audio} command reads the first audio stream of a file and attributes its steady lines to sources
in the order of Supplementary Table~\ref{tab:order}. The sections below elaborate on the description given in the main Methods.

\begin{table}[t]
\caption{The order in which the lines of a sound track are attributed to sources, with the sound track whose misreading
set the place of each step. The band edge, steps in a clock's phase, chunk marks, passes, small drones, impulses, and
speech are analyzed separately.}\label{tab:order}
\centering
\small
\begin{tabular}{@{}P{0.03\textwidth}P{0.17\textwidth}P{0.40\textwidth}P{0.30\textwidth}@{}}
\toprule
 & Source & How it is recognized & Reason for its place \\
\midrule
1 & The codec's frames & Multiples of $f_s/1024$ (AAC) or $f_s/1152$ (MP3) at a sample rate $f_s$; sums and differences of two encodings' families & In near-silence the codec makes lines that look like machinery (DOW-UAP-PR36, DOW-UAP-PR39) \\
\addlinespace
2 & The video's frame comb & Multiples of the frame rate, fitted from the comb's own first line, to 4.2\,kHz & An NTSC field rate, 59.94\,Hz, lies 0.06\,Hz from 60-Hz mains (AARO's FLIR video, DOW-UAP-PR113) \\
\addlinespace
3 & Power supplies & Harmonic series on 393--407\,Hz (aircraft power \cite{MILSTD704F}) or within 0.2\,\% of 50 or 60\,Hz (mains) & Each is a clock; the 3rd harmonic of 400/1.001\,Hz equals the 20th of 59.94\,Hz \\
\addlinespace
4 & Sidebands & Two lines placed symmetrically, 0.5--20\,Hz from a supply's harmonic & Apollo 14's tape puts a sideband at 67.7\,Hz, on a T56 C-130's blade-pass \\
\addlinespace
5 & Hum through a transport & A strong line within 1\,\% of 50 or 60\,Hz that wanders by at most 2\,\% & A tape's speed wanders, so its hum is not a clock (the Gemini 7 audio) \\
\addlinespace
6 & Electronic clocks & A family held as steadily as a crystal holds it, with a mark that rotating machinery does not make & DOW-UAP-PR166's 19.61-Hz comb was read as a propeller \\
\addlinespace
7 & Harmonic series & Any steadily rotating machinery; an aircraft is identified only by its geared tones & An MQ-9's blade-pass sweeps over a T56's \\
\bottomrule
\end{tabular}
\end{table}

\subsubsection*{Lines}
In each window, the \emph{excess} of the main Methods is the level $L(f)$ in decibels at frequency $f$ over its running
median within 25\,Hz on either side,
\begin{equation}
E(f) = L(f) - \operatorname*{median}_{|f'-f| \le 25\,\mathrm{Hz}} L(f').
\label{eq:excess}
\end{equation}
A \emph{line} is a local maximum of $E$ within $\pm0.5$\,Hz, and it must appear at the same frequency within 0.6\,Hz
in at least half of the windows. A line is \emph{steady}
when its frequency varies by no more than 0.2\,\% across the windows. A line attributed to a source at one step of
Supplementary Table~\ref{tab:order} is not considered at later steps.

\subsubsection*{The encoder: frames and band edges}
\label{sec:encoder}
A family of lines at multiples of a frame rate of AAC (Advanced Audio Coding) or MP3 that is not the file's own is
taken as an earlier encoding only where its chance probability is less than 1\,\% at the record's own
density of lines. The lines of two encodings mixed are sought at $a f_1 \pm b f_2$, for frame rates $f_1$ and $f_2$
and whole numbers $a \le 8$ and $b \le 2$. The band edge is read at the
file's own sample rate, from up to 300\,s of sound smoothed over 100\,Hz, and the common sample rates against which a
brick wall is compared run from 8 to 44.1\,kHz. Nothing remains above the lowest wall, so later stages leave no trace there.

The edge of the background is read from the median spectrum over 1-s pieces, so that a few loud seconds do not set
it. Where the loud passages extend at least 1\,kHz past a brick wall at which the background stops, this indicates that
the loud passages were mixed or cut in after that stage. A smaller gap is not sufficient, because a louder sound passing through a single
steep filter shows a higher edge. Where two edges lie 200\,Hz or more apart, we therefore compare the difference
between the two spectra just above the lower edge with its value 0.5--2\,kHz below it. Through a single filter this
difference holds, but through a separate stage the background falls away. A rise of 10\,dB or more indicates two
stages, a rise under 5\,dB indicates one filter, and anything in between is reported as undecided. The two edges of
the Gimbal video (a rise of 2.9\,dB), NASA-UAP-D010 (4.7\,dB), and AARO PR-017 (4.1\,dB) each indicate one filter, whereas
those of DOW-UAP-PR111 (56.5\,dB) indicate two stages.

\subsubsection*{Clocks: the frame comb, power supplies, and electronic clocks}
\label{sec:clocks}
The frame comb's lines are attributed up to 4.2\,kHz before the mains are considered. A power supply requires
one member among its first three harmonics and two among its first ten, and a supply that rests
only on lines shared with the frame comb is reported as possible. Mains
more than 0.08\,\% from nominal indicate a local supply or a retimed copy. In a record too short for the 30-s pieces
on which each clock is measured again, two supplies are separated using the harmonics at which they lie two bins apart. For example, the single 5-s
piece of DOW-UAP-PR106 gives 399.806 and 399.597\,Hz, where one blended reading gave 399.748\,Hz.

Rotors and propellers make dense combs, and two \emph{guards}, rules that refuse a reading, prevent them from being
read as supplies. A supply, a mains hum, or a pair of \emph{sidebands} (two lines placed symmetrically about a harmonic,
as a tape transport's flutter makes them) is rejected where its lines lie on a comb of spacing $f_0/m$ (with $m = 2$ to 16 for the
supply's fundamental $f_0$) that explains four more lines, two of them below $f_0$. Without this guard, an MV-22's
rotor comb had been read as an off-grid 50-Hz hum with sidebands, and a CH-47's shaft orders (the multiples of a
shaft's rotation rate) as 60-Hz mains. In the
final round of development, an aircraft's 400-Hz supply (its bus) gained the same guard, which applies where the comb has a chance
probability below 0.001 and its members above 500\,Hz are not held as steadily as a crystal holds them. The propeller
of a T-6 had produced a false supply from its line at 400.26\,Hz. On 2124 development recordings, the guard rejected
that supply alone and kept 55 buses.

\begin{figure}[t]
\centering
\includegraphics[width=\columnwidth]{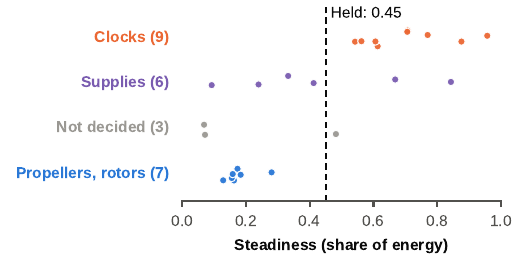}
\caption{Steadiness of each family of lines, measured as the median over the family's members (above 500\,Hz) of the
share of the sound energy within 0.07\,\% of each member that lies inside the width of one steady tone. Propellers and rotors
are from DVIDS cabin recordings, and the other families were measured in the PURSUE and AARO tracks. The dashed line
marks the threshold of 0.45 for a held family.}
\label{fig:steadiness}
\end{figure}

The steadiness by which a family is called \emph{held} (main Methods; Supplementary
Fig.~\ref{fig:steadiness}) is measured on a family followed through the spectrum of the whole record. The frequency of a
power grid wanders, so the steadiness of its hum is low. Of the four marks of an \emph{electronic clock}, the comb held to its 40th
harmonic or beyond must have 20 or more members. Each family must also be unlikely by accident (at most 0.001 over all families tried). A held family without a mark is reported as ``an electronic clock or a machine, not decided.'' A
clock of fundamental $F$ heard through the frame rate $f_\mathrm{fr}$ produces lines at $kF \pm j f_\mathrm{fr}$ ($j \le 3$), which are attributed to that clock when the record's own density of lines would produce so many less than once in 10\,000.

\subsubsection*{The mains: found, followed, and dated}
\label{sec:mains}
Where the line rules find no mains, the method first looks for three or more held lines among the harmonics of the
mains up to the 20th. Two lines suffice where they agree on the fundamental within 0.003\,Hz, since an outdoor
microphone can hear a grid's 6th and 10th harmonics more strongly than its fundamental. The method then looks for the
comb of the mains summed over the record, as in the targeted search for aircraft below, at a robust score
$z \ge 6$, and for harmonics whose frequencies wander together. A hum recorded through a tape transport is attributed to
the mains only where a held line at a higher harmonic supports it. To date a recording against a grid's frequency log, as in electric network frequency (ENF) analysis, the method
follows each of the first eight harmonics in 16-s frames stepped by 1\,s. It takes the mean of the two harmonics whose
frequencies correlate best (with a correlation of at least 0.5), or otherwise the 2nd harmonic. This works because a
change in the grid's frequency moves every harmonic alike, whereas a device's line near a harmonic holds still and
noise jumps.

\subsubsection*{The file's history: cuts, joins, and chunk marks}
\label{sec:history}
A cut that removes a time $\Delta t$ makes the phase of line $i$, of frequency $f_i$, jump by
\begin{equation}
\Delta\varphi_i = 2\pi f_i \Delta t \pmod{2\pi}.
\label{eq:phase}
\end{equation}
Each carrier of the main Methods must have no other line within 2\,Hz. It is mixed
down to zero frequency, low-passed to 1\,Hz, and sampled every 0.05\,s, and the straight lines fitted to its phase
on either side of an instant start 0.4\,s away. They give its jump $J_i$ and, from their scatter, its error
$\sigma_i$. A step $\Delta t$ improves the fit over no step by
\begin{equation}
\Lambda(\Delta t) = \sum_i \left[ \left(\frac{J_i}{\sigma_i}\right)^2 - \min\!\left( \left(\frac{J_i - 2\pi f_i \Delta t}{\sigma_i}\right)^2, 9 \right) \right],
\label{eq:lambda}
\end{equation}
where each difference is wrapped to $\pm\pi$, so that a carrier more than three errors away counts as disagreeing but
no worse. For normally distributed errors, $\Lambda$ is twice the logarithm of a likelihood ratio. A step is called at
$\Lambda \ge 36$ (six standard errors) on two or more carriers, where $\Lambda$ also stands 1.5 times above the 99th
percentile of the same search at the record's own instants away from any step. A step seen by a single source may be that source's own jump. The value of $\Delta t$ is
known only modulo the period of the lowest carrier that agrees. A mute is left out of the demodulation, so a muted
passage with no time lost is not called a step.

The scan locates a step to within about $\pm0.2$\,s. To place it in 10-ms blocks, a cubic for the slow wander plus a
single jump at a block's edge is fitted by least squares to the phase of its agreeing carriers
and then refined between edges, and the placed step's $\Delta t$ is the jump in this fit. Steps that share one
period are refitted at their placed instants before that period's chance probability is taken, given the record's own
rate of steps.

We call the mark that a join leaves in the sound's level a \emph{chunk mark}. Each channel is read at the
file's own sample rate in blocks of 0.25\,ms. A drop is taken against the median of the preceding 20\,ms and must
recover to within 3\,dB, and it is placed at the sample where the energy just before
it most exceeds the energy after it. The chance probability of a period is taken over every period tried. Finally, a record that reaches its
usual level within 10\,ms of its start or end indicates a cut there in the middle of a sound, because a fade takes
0.1\,s or more.

\subsubsection*{Aircraft by their geared tones}
\label{sec:aircraft}
A propeller or rotor makes a tone at its \emph{blade-pass}, the rate at which its blades pass, and at the harmonics of
that tone. The method identifies an aircraft only when a second tone, at a fixed ratio $R$ to the blade-pass, is heard
along with this series, because the ratio changes neither with the engine's speed nor with the aircraft's motion
(Methods of the main text). Governed propellers and rotors also hold their speed. For example, the blade-pass of a
C-130J lies within 0.03\,\% across 17 recordings. The comb must therefore also lie within the range measured in
flight, widened by 0.2\,\% for a propeller and by 0.3\,\% for a rotor. A propeller turns more slowly on the ground, so a match also indicates flight.

\begin{table}[!htbp]
\caption{The aircraft table, with a sourced propeller or rotor speed, and a blade-pass and second tone measured on DVIDS
cabin clips in flight. The ratio is the frequency of the second tone divided by that of the blade-pass, with its range over
the spans measured. The ``Geared'' column gives how many of a helicopter's geared tones can also identify it together. The speeds of the MV-22 in hover and of the UH-1Y are measured values.}
\label{tab:airframes}
\centering\small\setlength{\tabcolsep}{4pt}
\begin{tabular}{@{}lcccccc@{}}
\toprule
Aircraft & Blades & Speed (rpm) & Blade-pass (Hz) & Second tone (ratio) & Geared & Source \\
\midrule
C-130 (T56, 54H60) & 4 & 1020 & 67.65--68.45 & 8.129 (8.127--8.130) & -- & \cite{Lewicki1986} \\
\addlinespace
C-130J (AE2100, R391) & 6 & 1020 & 102.04--102.08 & 5.390 (5.389--5.391) & -- & \cite{EASAP087} \\
\addlinespace
H-60 (main rotor) & 4 & 258 & 17.20--17.28 & 4.611 (4.605--4.614) & 4 of 5 & \cite{Cross1993} \\
\addlinespace
CH-47 (two rotors) & 3 & 225 & 11.233--11.293 & 61.44 (61.430--61.470) & 5 of 7 & \cite{Ramasamy2015} \\
\addlinespace
MV-22, airplane mode & 3 & 333 & 16.588--16.625 & 55.49 (55.49--55.55) & -- & \cite{Schiff2009} \\
\addlinespace
MV-22, helicopter mode & 3 & 397 & 19.797--19.830 & 55.49 (55.41--55.50) & -- & \cite{Schiff2009} \\
\addlinespace
MV-22, hover & 3 & 410 & 20.39--20.60 & 55.49 (55.44--55.58) & -- & \cite{Karem2003} \\
\addlinespace
C-2A (T56, NP2000) & 8 & 1106 & 147.37--147.52 & 3.749 (3.747--3.751) & -- & \cite{Hall1999,Jamison2006} \\
\addlinespace
UH-1Y (main rotor) & 4 & 296 & 19.53--19.91 & 34.50 (34.48--34.52) & -- & \cite{Milliman2002,Shimp2001,Smith2005} \\
\addlinespace
CH-53E (tail rotor) & 4 & 699 & 45.91--47.29 & 0.4479 (0.4474--0.4485) & 4 of 7 & \cite{Roscoe1993} \\
\addlinespace
UH-1N (main rotor) & 2 & 324 & 10.64--10.80 & 5.1296 (5.1292--5.1298) & -- & \cite{FAAH4SW,MILSTD810H} \\
\addlinespace
T-6 (PT6A-68) & 4 & 2000 & 133.41--133.52 & 3.7476 (3.7467--3.7481) & -- & \cite{FAAA00009WI,FAAE26NE} \\
\bottomrule
\end{tabular}
\end{table}

Supplementary Table~\ref{tab:airframes} lists the twelve entries for ten kinds of aircraft, and the main Methods give
the origin of the second tone on the C-130, the T-6, and the helicopters. The tone follows the engine rather than the
propeller: on the C-130 and the C-2A, whose T56 engines turn different propellers, it lies at 553\,Hz. The CH-53E
entry uses the helicopters' ratio of the tail rotor's tone to the main rotor's in reverse, because in its cabin the
main rotor's comb is faint. It is therefore identified by its tail rotor's comb, with the main rotor's blade-pass as the
second tone.

\emph{Recordings behind each entry.} Each range was measured on DVIDS recordings made aboard the aircraft in
flight. The C-130 entry was set on 2 clips of AC-130H/U gunships (2011) and widened on 18 spans of 16 clips of
AC-130U/W, MC-130H, HC-130N/P, and C-130H aircraft (2012--2021), on 14 of which the second tone was heard, at the same
ratio. Gunships and other C-130s with T56 engines and four-bladed propellers therefore carry the same tones, and the
entry identifies the family, not the gunship. The C-130J entry was measured on 17 spans of 16 clips, two of them of the
C-27J; the H-60 on 5 clips; the CH-47 on 21 spans of 16 clips, with the second tone on 9 spans of 7; the MV-22 in
airplane mode on 14 spans of 11 clips, in helicopter mode on 9 spans of 8 clips and 7 training clips, and in the hover
on 24 clips; the C-2A on 3 spans of 2 clips; the UH-1Y on 12 spans of 10 clips; the CH-53E on 18 spans of 15 clips,
with the second tone on 14 spans of 11; the UH-1N on 3 clips, with the second tone on 2 spans; and the T-6 on 15 spans
of 8 cockpit recordings, with the second tone on 14.

\emph{Notes on the entries.} The H-60's second tone is its tail rotor's blade-pass, whose design ratio is 4.6136~\cite{Cross1993}. The speed of the MV-22 in hover was measured at 408--412\,rpm (takeoff, hover, and landing); the
source gives 412. The speed given for the C-2A is the one published for the E-2C, which carries the same
propeller on a T56 engine, and the measured blade-pass agrees with it. The second tone of the C-2A lies within 0.03\,\% of its propeller's 30th shaft order, and that of the
T-6 within 0.064\,\% of its propeller's 15th, so each is accepted only when nearer its own ratio than that order. The
UH-1Y's speed is measured, 295.6\,rpm on 12 spans of 10 clips, and is published as ``about 300''~\cite{Milliman2002} and, for the AH-1Z, which was developed with the same four-bladed rotor system~\cite{Shimp2001}, as 296~\cite{Smith2005}. The UH-1Y is identified only with a third tone at 139.5 times the blade-pass (139.43--139.56).
The CH-53E's blade-pass range, 45.91--47.29\,Hz, is the part of the measured 45.66--47.36\,Hz that the entry's window
holds, and its second tone is the seven-bladed main rotor's blade-pass. The UH-1N's second tone is its tail rotor's
blade-pass, and the UH-1N is identified only with a third tone at 71.35 times the blade-pass (71.34--71.43).

\emph{Reading the pair.} The main Methods list the five ways in which the method reads the pair of tones. From the
lines, a series within 1.5\,\% of an entry's blade-pass matches that entry ($\pm0.75$\,\% for the
Osprey's top setting and $\pm1.1$\,\% for the UH-1Y). To identify the aircraft, the second tone must lie within
0.15\,\% of $R$ times the measured blade-pass, appear as a peak 8\,dB above its surroundings in at least 30\,\% of the
windows, and hold its frequency to within 0.15\,\%. It must also appear in more windows than the record's rate of chance peaks in neighboring bands would give (binomial test at 1\,\%). A lone line, which is a blade-pass whose
harmonics are too weak to form a series, can identify an aircraft only together with its tone, and only if it is not
a member of a finer comb heard above it. The targeted search finds a comb at a robust score
$z \ge 6$ with at least 60\,\% of its harmonics standing 4\,dB. In noise, a C-130 keeps only its blade-pass and its second
harmonic, and such a comb of two members identifies a C-130 or C-130J only where the tone's own peak lies within
0.06\,\% of $R$ as a single line. A tone followed in step with the rotor identifies an aircraft
only where a steady line at that frequency would lose 6\,dB in the resampling and the tone stands 1\,dB higher when
followed than when read directly. A helicopter's other geared tones, counted together at one fundamental, identify it
at the counts in the ``Geared'' column of Supplementary Table~\ref{tab:airframes}. When we placed these rules where
nothing is geared to them, they fired on
none of 6560 (CH-47), 7008 (H-60), and 16\,928 (CH-53E) placements. Summed window by window, a tone must reach $z = 8$
(or 12 for the geared tones summed). This \emph{integrated} reading is the weakest evidence, so it identifies only one
aircraft, and none alongside an aircraft identified by any other reading. The toolkit's method
notes~\cite{mcdonald} give the other constants of each reading, and each guard with the false identification that
set it. For example, a blade-pass that is
a member of a slower comb that is present identifies nothing, because the sixth and ninth rotor harmonics of a CH-47
fall on the blade-pass of a T56 and of a C-130J.

\emph{Phones and low cuts.} The phones we
measured (DOW-UAP-PR117 and DOW-UAP-PR118, an iPhone 13, AARO's Flyby video, and an editing app's copy of a phone clip) cut at
35--100\,Hz (a \emph{low cut}, a filter that removes the lowest frequencies), apply no measurable gain riding (automatic changes of level), and remove no steady tone. A low cut is most costly for the rotorcraft,
whose combs lie at low frequencies, and through the narrowband phone arm of the mixing test
(see Validation design) the lines alone never identified a rotor (0 of 2443 readings). The record's own low cut is
read from its noise floor as the top of the bands from 8 to 150\,Hz that lie 20\,dB or more below the floor at
200--500\,Hz. A cut of 120\,Hz or
more is more than a phone's microphone produces, and indicates a call, a voice memo, or a copy made by a messaging app.
The method notes give the rules by which a rotor is read above a low cut.

\emph{Withdrawn and not built.} The P-3 has the same T56 engines and four-bladed 54H60 propellers as the C-130, with a blade-pass near 68\,Hz, but the two P-3 cabin recordings that we found carry no tone at 8.13 times the blade-pass, and one at 23.385 times it instead. In these two recordings, the second tone therefore separates a C-130 from a P-3, but they are too few to show that it always does. A P-3 entry, the T56 family identified by a 1590-Hz tone, and C-130Hs refitted with
eight-bladed propellers were withdrawn after they identified the wrong aircraft in planted studies. A
C-27J, which has the same engines and propellers as the C-130J, carries exactly the C-130J's tone and is identified as
a C-130J. We built no entry for the CH-53K, AH-64, MH-65, UH-72, MQ-9, A400M, or civil types, because no sourced speed or no
recordings were available for them.

\subsubsection*{Other readings}
\label{sec:other}
The method also looks for an aircraft passing a microphone (in any record not made aboard an aircraft), for small
multirotors, and for impulses and bursts, and with \texttt{--speech} it transcribes speech (Methods of the main text).
In the released tracks, these readings found no passing aircraft, no multirotor, and no gunfire. Their rules are
left to the toolkit's method notes~\cite{mcdonald}, and the data package holds their results on public benchmarks and
on the Argyle microphone, where the passes detected were checked against the site's log of the positions that
aircraft broadcast.
A microphone that travels with an aircraft hears its machinery without Doppler shift, so no released track can give its
own platform's speed from a pass.

The default transcription model is large-v3-turbo. Without the voice activity
detector, every model produced words from noise on 15--21 of the 22 PURSUE and AARO channels that contain no speech, and
with it, no model did. The detector responds to a voice's absolute level, not to its level above the noise, so a record
whose background in the speech band (300--3400\,Hz) is below $-50$\,dBFS is also read with its level raised until the
background stands at $-50$\,dBFS. Words that the detector hears only in this reading are added to the transcription and
marked. This reading was added after the sealed tests and was measured on development material only. A conversation
mixed into six Argyle recordings was found in all six at $-70$\,dBFS, whereas as recorded it was missed at $-60$\,dBFS
and below. The added reading wrote no words on the 22 channels without speech, but it wrote 4 words on 3 of 120
AeroSonicDB background clips, two of them on birds, and one word on 1 of the 946 Argyle files. A word heard only in the
raised reading may therefore be a bird.

\subsection*{Validation design}\label{sec:design}

The main Methods describe the final round of development, the two versions of the code that every test compares (the
final version, commit 606a883, and the previous version, commit 9c3653c), and the seal of 29 November 2026. The
validation sets twice decided between rules. The sealed spans
were analyzed on their own (T1) and mixed into the released tracks (T2). The benchmarks' test splits (T3) were analyzed
by the final version, alongside the earlier results of each, and the field set (T4) by both versions.

\emph{The mixing test.} In
T2, the 7 tracks for each span are dealt from one shuffled order of the 35, so that every track is used equally
often. A trial is the span and a stretch of the track as long as the shorter of the two. The levels of the main
Methods are ratios of the span's power to the track's in the band the method analyzes (12--4000\,Hz). Each trial
passes through three arms. Arm $e$ is the release's encoding
(AAC at 48\,kHz and 96\,kb/s). Arm $p$, a narrowband phone, adds a band-pass of 150\,Hz--7\,kHz, a $\pm15$-dB gain
rider, and AAC encoding before the release encoding. It represents the worst case for a voice band and is kept for
comparison with earlier tests. Arm $i$, a smartphone capture, adds a fourth-order high-pass filter at 45\,Hz, a causal
gain control, and AAC encoding. This gives 3654 pairs and, at the eleven levels and alone, 43\,848 readings per arm,
where a reading is the analysis of one pair at one level. The quantities, fixed beforehand, are P1, the share of trials identified when the span is
analyzed alone; P2, the level at which half of those are still identified; P3, the level at which an ideal detector
detects half of them, together with its gap to P2; and P4, the false identifications. The ideal detector is given each
span alone, so it knows where the span's tones lie in every window. It tests the identifying tone, or all of the geared
tones together, at a false-alarm rate of 0.1\,\%, and because it requires no comb, it represents a ceiling.

\emph{Strict and co-presence scoring.} Under strict scoring, an
identification of another aircraft in the table is wrong, and a span identified as both its own aircraft and another
is mixed. During the final round, both
versions identified H-60s on spans of C-130J tankers refueling HH-60G helicopters that were visible in frame, and the
strict score counts these identifications as wrong. The co-presence annotation of the main Methods marks each other
table aircraft that a span's web page text says is present as seen, stated, or possible. An identification of a seen or
stated aircraft is \emph{co-present}, which is neither correct nor wrong.

\section*{Supplementary Note: Results of the tests}\label{sec:results}

Table~2 of the main text summarizes the tests of each reading, with exact binomial intervals. This note gives in full
the tests of the readings that the main text uses. The data package holds the results of the other readings on the
benchmarks' test splits (T3).

\subsection*{Identifying aircraft}
\label{sec:naming}
\emph{The sealed set analyzed alone (T1).} Of the 289 spans of aircraft in the table, the final version identified 170
and the previous version 127, with 44 gained and one lost (exact McNemar test~\cite{McNemar1947}, $p = 2.6 \times 10^{-12}$). Most of the gain comes from the three new entries. On the entries common to both versions, the final version identified 132 against
127 (6 gained and 1 lost; $p = 0.12$), a difference that is not statistically significant. For aircraft in flight, the
final version identified T56 C-130s in 8 of 22 spans, C-130Js in 33 of 48, H-60s in 26 of 46, and CH-47s in 14 of 15.
It identified CH-53Es in 24 of 31 spans, T-6s in 8 of 9, UH-1Ns in 3 of 7, and UH-1Ys in 17 of 35. It identified
MV-22s in 4 of 6 spans in airplane mode, 3 of 7 in helicopter mode, 18 of 33 in which the mode was not seen, and 2 of
11 on the ground. The single C-2A span was not identified. Under strict scoring, the final version made one wrong
identification and one mixed, and the previous version one mixed. All were H-60s identified on two spans of tankers refueling H-60s visible in frame (an MC-130J with an MH-60 behind its ramp, and an HC-130 with HH-60s
seen through its door), so under co-presence scoring neither version identified any span wrongly. Neither version
identified any of the 233 spans of 59 other kinds of aircraft, although one C-130H whose propellers are not visible was
identified as its T56 family. The sealed set's T56 C-130s are C-130Hs and HC-130s. It held no P-3, and AC-130s only as receivers seen from tankers.

\emph{The sealed set in mixes (T2).} Supplementary Table~\ref{tab:mix} gives the results. Through every arm the final version identified more trials alone than the previous version (P1), and half of them were still identified 5.3 to 6.0\,dB below the track (P2); the ideal detector, through the release encoding, detected half at $-26.0$\,dB, a gap of 19.9\,dB. Much of the
gain in the release arm comes from the new entries, while through the phones the gain comes from rotors that are now
read above a phone's low cut.

\begin{table}[t]
\caption{Results of the sealed mixing test (T2) for both versions of the code. P1 to P4 and the arms $e$, $p$, and $i$
are defined under Validation design. P2 and P3 are each taken over the version's own trials identified alone, and P4 is
the share of readings that identify another aircraft (other) or identify a table aircraft as another (table). The
95\,\% intervals are given in brackets.}
\label{tab:mix}
\centering
\footnotesize
\setlength{\tabcolsep}{4pt}
\begin{tabular}{@{}lcc@{}}
\toprule
 & Final (606a883) & Previous (9c3653c) \\
\midrule
P1 $e$ (\%) & 53.6 [47.1, 60.9] & 39.6 [33.0, 46.5] \\
P1 $p$ (\%) & 43.5 [37.0, 50.6] & 25.8 [20.2, 32.1] \\
P1 $i$ (\%) & 49.9 [43.4, 57.3] & 29.6 [23.7, 36.2] \\
P2 $e$ (dB) & $-6.0$ [$-9.2$, $-3.0$] & $-4.4$ [$-7.7$, $-0.8$] \\
P2 $p$ (dB) & $-5.3$ [$-8.7$, $-2.2$] & $-4.3$ [$-8.3$, $-0.8$] \\
P2 $i$ (dB) & $-5.6$ [$-9.3$, $-3.0$] & $-5.3$ [$-9.0$, $-2.2$] \\
P3 $e$ (dB) & $-26.0$ [$-30.3$, $-22.3$] & $-24.0$ [$-28.7$, $-20.0$] \\
Gap $e$ (dB) & 19.9 [16.3, 24.0] & 19.6 [15.6, 24.4] \\
P4 $e$ other (\%) & 0.1 & 0.1 \\
P4 $e$ table (\%) & 0.2 & 0.1 \\
P4 $i$ table (\%) & 0.4 & 0.0 \\
\bottomrule
\end{tabular}
\end{table}

\emph{Wrong identifications in mixes.} Under strict scoring, the readings with a wrong identification, an extra
identification, or an identification of another aircraft rose from 43 to 66 through the release encoding, from 5 to 12
through the narrowband phone, and from 16 to 89 through the smartphone capture. Under co-presence scoring, the wrong
ones rose from 7 to 8, from 5 to 7, and from 10 to 23, respectively, and the rest are H-60s identified on spans of
tankers refueling H-60s. The final version's new wrong identifications are of three kinds. The first concerns A-29
cabin recordings. One was identified as a T-6 in two readings through the narrowband phone, from a lone line, because
the A-29's PT6A-68C turns its propeller at the T-6's 2000\,rpm, so its fourth shaft order and its turbine's tone form
the T-6's pair. Another was identified as a CH-53E in one reading at 0\,dB through the release encoding. The second
kind is a multirotor recorded from the ground, which was identified as a T-6 in one reading at $-12$\,dB, from a lone
line. The third is a UH-1Y cabin recording that was identified as a CH-47 in 15 new readings, all through the
smartphone capture. That arm had been analyzed alone during the final round but never mixed at full scale, a gap in the round's own testing that the sealed test revealed. No code was changed after the seal.

\emph{The validation sets.} On the validation set analyzed alone, 52 of 87
spans of aircraft in the table were identified (44 by the previous version). In mixes, correct readings rose from 1675
to 2139 through the release encoding and from 1095 to 1784 through the narrowband phone, with no wrong or false
reading. On the reserve set, the second validation set, both versions identified 24 of 45 spans, and every wrong reading in its mixes was
co-present (an HC-130 refueling an HH-60G).

\emph{Where the gap lies.} To locate the gap, we gave the method the ideal detector's knowledge one piece at a time,
on a development set analyzed with the previous version through the release encoding. Given the comb, the comb test
loses the most (about 10--14\,dB), the
tone test about 5\,dB, and not knowing the fundamental 0--2\,dB. A detector that sums tones over windows without the
guards identified 79 table readings as another aircraft on that set. At the method's rate of false identifications,
only about 1--2\,dB of the gap can be recovered, and the integrated reading recovers part of it. The length of a record
sets the share identified alone (25\,\% under 20\,s and 64\,\% at 60--120\,s), but not the gap.

\subsection*{False identifications: every count}
\label{sec:false}
In the sealed set, none of the 233 spans of other aircraft was mistaken for a table aircraft when analyzed alone, and in
mixes 0.1\,\% of the release arm's readings named another aircraft. The decoys, recordings of no table aircraft, were
mistaken for one by both versions in 4 of the 1050 runs of the synthetic decoys and in 1 of the 1680 runs of the real
decoys. No aircraft was identified in
AeroSonicDB's 1479 training clips, its 99 test aircraft, or its 317 test background clips, or in Argyle's 593 pieces. The multirotor reading identified one piece of 593 at
Argyle, which is unexplained but most likely a distant aircraft.

\subsection*{The file's history and the mains}
\label{sec:historyresults}
The steps that the final version calls are those of the previous version, although their instants, their $\Delta t$,
and the periods fitted to them moved. When we planted an electronic comb in the tracks through the release encoding, the method
classified it as electronic in 59 of 70 runs at 24\,dB, and it never classified a planted wandering propeller as
electronic. An earlier encoding was
detected in 8 to 10 of 10 runs where a track's sound reaches the release's brick wall. Cuts of three times the smallest
step a track can show were found in 11 of 20 runs, and muted passages were never called a step (0 of 38). Once placed,
a planted step's instant is known to a median of 5.3\,ms through the release encoding, compared with 45--84\,ms for the
scan. On the planted cuts of ENF-WHU (found in 75 of 212), the median error of $\Delta t$ fell from $+0.162$ to
$+0.021$\,ms. No chunk-mark period was found on 576 channels of 2091 development files, on 1000 records of random drops,
or on Argyle's 593 pieces. Chunk processing planted through a later AAC encoding was found on 19 of 25 channels with
13-ms fade-ins, and on 5 of 25 channels whose fade-ins alternate between 2.5 and 13\,ms.

On ENF-WHU, which is development data reread by the final version, the method found the mains in 98 of the 130
recordings that contain them and in none of the 50 files that do not (10 recordings and 40 crops of them). It dated 115 of the 130 recordings to within 5\,s of
their true time of day. Its mean squared error of the mains frequency in 16-s frames is $32.5 \times 10^{-5}$
($19.9 \times 10^{-5}$ over the 98 found), where the best published value is $13 \times 10^{-5}$ and that of a single
tone is $54 \times 10^{-5}$~\cite{Hua2021b}. On the benchmark's crops of 5, 8, and 10\,s, 50 with mains hum and 50
without~\cite{Korgialas2023}, its accuracy is 68, 72, and 66\,\% (area under the curve 0.72--0.78), where detectors
built for such excerpts reach 80--87\,\% at 5\,s~\cite{Korgialas2023,Korgialas2026}, because it requires a line to
hold over many windows. On the Argyle microphone it found the 60-Hz mains in
467 of 593 pieces.

\subsection*{The field set (T4)}
Both versions analyzed all 94 clips once. Of these, 14 are silent (13 contain digital
silence and one has no sound stream). Neither version identified an aircraft in any of the others. Both versions
found steps at a period on the clock lines of one unresolved clip. The final version alone detected a low cut above 30\,Hz, as a phone or a copy makes, on 16 clips. It detected an aircraft passing on one clip of a resolved case whose
explanation involves aircraft (the 1997 Phoenix lights). It identified a multirotor on three clips, none of them confirmed. Two of these are very likely false: a news clip of a balloon over Miyagi in 2023, which was resolved as a
balloon, and a 90-minute documentary of music and narration. The third, in an unresolved clip, rests on two combs
12\,\% apart, at 104 and 117\,Hz, in one 6-s piece, which is the same pattern as the machine sounds at Argyle.

\section*{Supplementary Note: Earlier copies with sound}\label{sec:copies}

\emph{The question.} Three released clips whose sound is digital zero have an earlier public copy that carries sound:
DOW-UAP-PR123 and DOW-UAP-PR124, of the USS Omaha in July 2019, in a copy posted by J.~Corbell on YouTube and X on 14 May 2021 (field-set
clips fs001 and fs070), and AARO's Al Taqaddum clip, from an aerostat's infrared sensor in October 2017, in a copy he
posted on 9 January 2024 (fs012 and fs073). A copy with sound shows that the release removed a recording's sound only if
that sound came from the recording, not from the room where a screen was filmed. Every other reading of the method takes
the two channels mixed into one, and its readings of a recording chain look for electrical marks. On these copies they
found a low cut at 12\,Hz, which is lower than the 42\,Hz of the phone recordings DOW-UAP-PR117 to DOW-UAP-PR119. They found no mains,
power supply, clock, or chunk mark, and no band edge other than the encoders'. We therefore added a reading of the two channels, after the
sealed tests.

\emph{The reading.} Both channels are read at 16\,kHz in 2048-sample Hann windows every 1000 samples. Their cross and
power spectra are summed per second. The magnitude-squared coherence is taken for each sixth-octave band from 63\,Hz to 4\,kHz as
the median over the band's bins. Above 4\,kHz, AAC's intensity stereo, a coding tool that stores one signal for both
channels, can make the channels one signal. The reading assigns each record the first of these channel layouts that applies:
\begin{itemize}
\item \emph{one silent}, where one channel is digital silence or 60\,dB under the other;
\item \emph{copied}, one signal in both channels, where the side-to-mid power is $-40$\,dB or less, or nine bands in ten
  reach 0.98;
\item \emph{separate}, a different signal in each channel, where no band exceeds 0.15;
\item \emph{two microphones}, where the bands up to 160\,Hz hold a median of 0.8 or more and the deepest three-band running
  median under 2.5\,kHz lies at least 0.4 below that;
\item \emph{related}, for anything else, such as a mix, a tape's two tracks, or microphones in wind.
\end{itemize}
With less than 4\,s of sound, the reading reports only the copied and one-silent layouts. For two microphones $d$ apart, the reading fits the curve from
63\,Hz to two bands past the dip with $A\,\mathrm{sinc}^2(2\pi f d/c) + B$~\cite{Cook1955}, where $c$ is the speed of sound, $B \ge 0$, and $A + B \le 1$. A 95\,\%
interval for $d$ comes from 200 bootstrap draws of 5-s blocks. The reading reports a spacing only where the fit's root-mean-square (rms) residual is at most 0.12, and where the
channels do not agree again above the dip, as they do after some phones' processing. For each steady line, the reading gives the coherence, the phase,
and the level between the channels at that line, over 4-s windows. A steady phase difference larger than 3$^\circ$ and
three standard errors~\cite{Bendat2010} indicates that the sound came through the air, from one place. The same phase
in both channels indicates that it was made in the recorder or mixed in, or that it came from straight ahead. Runs of
three or more seconds at 0.99 coherence or more, with side-to-mid power of $-25$\,dB or less between 300 and 2000\,Hz,
are read as stretches of one signal mixed in. A voiced burst is read as heard through the air where its coherence from 1
to 3.4\,kHz is below 0.8, and as mixed in on a wire where it is 0.97 or more.

\emph{Development and test.} We set the rules on the released tracks and these copies, which we first measured with a
separate script. That script compared fixed bands, and it missed PR-017, a phone clip whose channels lose their agreement
by 356\,Hz but agree again above 1.4\,kHz. This clip set the dip and recovery rules. The released tracks are therefore
development data for this reading. A separate Claude agent that never saw the code then built a known-answer set of 152 recordings
and three phone clips, labeled from how each was made. Microphone pairs at known spacings came from DREGON~\cite{Strauss2018}
and RECORD~139~\cite{REC139}. Recordings with one signal copied to both channels, a different signal in each, a silent
channel, and mixes were built from DREGON and DVIDS development recordings, and stretches of one signal and steady tones were planted. Each
recording was encoded as AAC at 96\,kb/s. The set was read once, as AAC and as WAV, and scored by a protocol fixed before
the reading. The reading leaves every other field of the method's readings of all 186 released records and all 94 field-set
clips unchanged. Of these, 279 are identical, and one field-set clip differs only in two fields that are undefined in both readings.

\emph{The test} (Supplementary Table~\ref{tab:channeltest}). The reading called no recording two microphones unless
two microphones made it, it called no microphone pair one signal, and it read every copied, separate, silent-channel,
and mixed recording as made. Of the 72 microphone pairs under 50\,cm apart, it called 15 two microphones as AAC (16 as
WAV) and the rest related. As AAC, it found 15 of the 17 pairs whose microphones were out of the wind and none of the 55
under the drone's own running rotors, whose wash brought the low bands' coherence down to 0.001--0.07, as wind noise
does. The fitted spacing ran low, so it gives a rough size for the device rather than a measurement. The one stretch of
one signal found where none was planted is in an app-edited phone clip whose sound may hold one.

\begin{table}[!htbp]
\caption{The one-time test of the reading of the two channels, on the known-answer set as AAC (as WAV, where different).
Pairs 0.5\,m or more apart (RECORD~139, five) are outside a short distance and are not scored. One phone clip seen in
development is not scored.}
\label{tab:channeltest}
\centering\small
\begin{tabular}{@{}P{6.2cm}rP{6.2cm}@{}}
\toprule
Recordings, by how they were made & Number & Read \\
\midrule
One signal copied to both channels & 24 & copied, 24 \\
\addlinespace
A different signal in each channel & 24 & separate, 24 \\
\addlinespace
One channel silent & 20 & one silent, 20 \\
\addlinespace
Mixes of two recordings in both channels & 10 & related, 10 \\
\addlinespace
DREGON pairs, 8.7--16.8\,cm, motors off & 9 & two microphones, 9 \\
\addlinespace
RECORD~139 ground pairs, 11.6--50\,cm, under a flyover & 5 & two microphones, 4; related, 1 \\
\addlinespace
Phone clips & 3 & two microphones, 2; related, 1 \\
\addlinespace
DREGON pairs, 8.7--16.8\,cm, one or all rotors running & 55 & related, 55 (WAV: 54; two microphones, 1) \\
\midrule
Spacing, where a size was said & 13 & fitted over true: median 0.75 (0.32--1.32); within 25\,\%, 6; interval holds the truth, 4 \\
\addlinespace
Stretches of one signal planted (in pairs read as two microphones) & 4 & found within 1.5\,s, 4; one found where none was planted \\
\addlinespace
Tones planted through the air / in the recorder (same pairs) & 3 / 1 & air, 3 / same in both, 1 \\
\bottomrule
\end{tabular}
\end{table}

\emph{The released tracks} (Supplementary Table~\ref{tab:copies}). Of the 36 released tracks with sound,
DOW-UAP-PR36 and DOW-UAP-PR39 carry sound in one channel only,
and DOW-UAP-PR44 carries a different signal in each. The ten that carry two partly related signals are seven NASA
recordings, AARO's Puerto Rico video, its animation, and PR-002. A track with one signal in both channels may still come
from a hand-held device, as the phone recordings DOW-UAP-PR117 to DOW-UAP-PR119 and Corbell's hand-held video from the
Omaha's deck (fs075) do.

\begin{table}[!htbp]
\caption{The reading of the two channels on the earlier public copies and on the released tracks with sound: its layout,
the median coherence of the bands up to 160\,Hz, the deepest band under 2.5\,kHz, and the spacing a diffuse field fits
(with its 95\,\% bootstrap interval), where one is fitted. How each released clip was made is quoted from AARO's
description.}
\label{tab:copies}
\centering\small\setlength{\tabcolsep}{5pt}
\begin{tabular}{@{}P{3.4cm}P{3.0cm}P{2.1cm}P{1.6cm}P{2.4cm}P{2.0cm}@{}}
\toprule
Recording & How it was made & Layout read & Coherence to 160\,Hz & Deepest band under 2.5\,kHz & Spacing (cm) \\
\midrule
\multicolumn{6}{@{}l}{\emph{Earlier public copies}} \\
Omaha copy of DOW-UAP-PR123 and DOW-UAP-PR124, YouTube (fs001) & phone filming a display & two microphones & 0.96 & 0.09 at 1.1\,kHz & 13 (11--15) \\
The same, X (fs070) & & two microphones & 0.96 & 0.10 at 1.1\,kHz & 13 (11--15) \\
\addlinespace
Omaha radar video, YouTube (fs002) & radar screen filmed, same ship; not released & two microphones & 0.94 & 0.08 at 1.6\,kHz & 19 (16--23) \\
The same, X (fs071) & & two microphones & 0.94 & 0.07 at 1.6\,kHz & 19 (16--23) \\
\addlinespace
Al Taqaddum copy, YouTube (fs012) & screen filmed at an angle, set in a titled frame & two microphones & 0.99 & 0.04 at 2.3\,kHz & not read$^a$ \\
The same, X (fs073) & & two microphones & 0.99 & 0.04 at 2.3\,kHz & not read$^a$ \\
\addlinespace
\multicolumn{6}{@{}l}{\emph{Released tracks with sound (36)}} \\
DOW-UAP-PR072 & phone's rear-facing camera & two microphones & 1.00 & 0.49 at 1.0\,kHz & 10 (9--11) \\
\addlinespace
AARO Flyby & by the pilot in the cockpit & two microphones & 0.99 & 0.33 at 0.6\,kHz & 15$^b$ \\
\addlinespace
AARO PR-017 & phone's rear-facing camera & two microphones & 0.94 & 0.14 at 0.3\,kHz & not read$^c$ \\
\addlinespace
DOW-UAP-PR117 to DOW-UAP-PR119 & phone filming a display & copied & & & \\
\addlinespace
17 others & sensor videos and NASA recordings & copied & & & \\
\addlinespace
DOW-UAP-PR36, DOW-UAP-PR39 & & one silent & & & \\
\addlinespace
DOW-UAP-PR44 & & separate & & & \\
\addlinespace
10 others & sensor videos, an animation, and NASA recordings & related & & & \\
\bottomrule
\end{tabular}

\smallskip
\raggedright\footnotesize $^a$ A poor fit (rms residual 0.19). $^b$ 9.6\,s of sound: too short for an interval.
$^c$ The channels agree again above 1.6\,kHz, as some phones' processing makes them, so no size is said.
\end{table}

\begin{figure}[!htbp]
\centering
\includegraphics{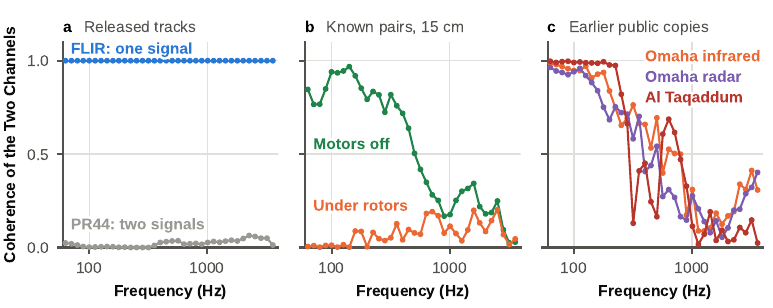}
\caption{Coherence of the two channels in sixth-octave bands, as the method's reading of the two channels measures it.
(a)~Released tracks: AARO's FLIR video carries one signal in both channels, and DOW-UAP-PR44 a different signal in each. (b)~Two
DREGON microphones 14.8\,cm apart from the test set: with the drone's motors off, they agree at low frequencies and lose
that agreement toward 1\,kHz, and under the drone's running rotors they agree at no frequency. (c)~The earlier public
copies on YouTube of DOW-UAP-PR123 and DOW-UAP-PR124 (Omaha infrared), of the Omaha's radar screen, and of AARO's Al Taqaddum clip, which
all lose their agreement as two microphones in a room do.}
\label{fig:channels}
\end{figure}

\emph{The earlier copies.} All six of Corbell's posts of these videos read as two microphones: the Omaha copy, the Omaha
radar video, and the Al Taqaddum copy, each posted on YouTube and on X (Supplementary Table~\ref{tab:copies};
Supplementary Fig.~\ref{fig:channels}). The spacing fitted to the Omaha copy, 13\,cm, is consistent with the size of a
hand-held device. Its three voiced bursts were heard through the air (coherence 0.28--0.49 from 1 to 3.4\,kHz). One of them lies
within the radio call ``Break, Omaha, \ldots, Rafael Peralta, pass ability to launch helo ASAP'' (20.8--26.9\,s), which indicates that the
call too was a radio played in the room. In Corbell's video of the Omaha's radar screen, from the same ship about 70 minutes
earlier and not released (fs002), the phases between the channels show that a 118.63-Hz tone and the first two members of a
483.21-Hz family came through the air (8$^\circ$, 36$^\circ$, and 12$^\circ$ apart, respectively). The frames of
DOW-UAP-PR123 and DOW-UAP-PR124 match the copy's: their frame-brightness and frame-difference signatures correlate with the copy's at
$r = 0.71$ (DOW-UAP-PR123) and 0.56 (DOW-UAP-PR124), against at most 0.43 at any other offset or for any other clip.
Whatever sound the release removed from DOW-UAP-PR123 and DOW-UAP-PR124 was therefore the room's.

The 125\,s of the Al Taqaddum copy are steady noise, with no voice and no event, and four of its steady tones, at 126, 178, 651, and 1016\,Hz, came
through the air. Whether this is the noise of the room where the screen was filmed, or a recording laid in when the copy
was edited, cannot be told from the sound. In either case it was recorded by two microphones and was not copied from the
sensor's recording. AARO's own copy is the aerostat sensor's 17.5-min recording at 640 by 480 pixels.

\section*{Supplementary Note: Reproducing the joins}\label{sec:repro}

Four released sound tracks, those of DOW-UAP-PR36, DOW-UAP-PR44, DOW-UAP-PR113, and AARO's PR-002, are joined from
pieces of 20\,s (main text). This note describes how we read the marks at the joins, the operations that reproduce them,
and the test of the video export of Microsoft PowerPoint. These measurements are not part of \texttt{mcdonald audio}, and
their scripts are in the data package.

\emph{The marks.} The quiet channel of DOW-UAP-PR36, DOW-UAP-PR44, and PR-002 holds a steady offset, so its level after a join
is a decoder's response to a constant. AAC encodes sound in overlapping frames of 1024 samples, and each decoded frame
is completed by the frame before it. A frame decoded alone, with no frame before it, gives a level of
$w(n)\,[w(n) - w(1023 - n)]$ times the constant over its samples $n = 0$ to 1023, where $w$ is the rising half of the
encoder's window. For the sine window this is $\sin^2\theta - \sin\theta\cos\theta$ with
$\theta = \pi(n + \tfrac{1}{2})/2048$. We fitted this curve at each join, for the sine and the Kaiser--Bessel-derived
window, with the position of the join and the phase of the frame free (Supplementary Table~\ref{tab:pptmarks} gives
the residuals). The frame phase at
the join alternates between 0 and 512 to within a few samples, as pieces of 960\,000 samples must, because that number
leaves a remainder of 512 when divided by 1024. The frames run on one grid from the start of the file. A straight line through the
positions of the joins gives the length of the pieces, and the joins are
counted from the first sample of the file. The missing samples are
at the end of each piece, because the curve of the frame decoded alone begins exactly at the join, and the pieces are
joined without a crossfade.

\begin{table}[!htbp]
\caption{The marks of the 20-s joins in the released files and in the videos exported from three versions of
PowerPoint, two for Windows and one for Mac. Piece lengths are the slope of a straight line through the positions of
the joins, with its standard error. Where one entry spans both Windows exports, they agree. A check (\yes\unskip) marks an
export's result that matches the released files and a cross (\no\unskip) one that does not. The export from Office LTSC 2024
matches them except in its first piece, which is marked in the rows First piece and Start of the sound.}
\label{tab:pptmarks}
\centering\small\setlength{\tabcolsep}{4pt}
\begin{tabular}{@{}P{2.2cm}P{4.2cm}P{2.9cm}P{2.9cm}P{2.6cm}@{}}
\toprule
Mark & Released files & Export, PowerPoint for Microsoft 365 (version 2611) & Export, Office LTSC 2024 & Export, PowerPoint for Mac (version 16.115.3) \\
\midrule
Sample rate before the release's encoding & 44.1\,kHz, from the piece length; DOW-UAP-PR36 and DOW-UAP-PR39 carry the tones of an encoding at 44.1\,kHz & \multicolumn{2}{@{}P{5.9cm}@{}}{\yes 44.1\,kHz} & \no 48\,kHz, the test video's rate \\
\addlinespace
Piece length, samples at 48\,kHz & DOW-UAP-PR36, $959\,966.23 \pm 0.06$ (6 joins); DOW-UAP-PR44, $959\,966.27 \pm 0.02$ (15); PR-002, $959\,966.5 \pm 0.2$ (3) & \yes $959\,966.29 \pm 0.05$ (7 joins) & \yes $959\,966.21 \pm 0.05$ (7 joins) & \no no joins \\
\addlinespace
Piece length, samples at 44.1\,kHz & 881\,969.0 & \yes 881\,969, all seven pieces & \yes 881\,969, six pieces; the first 882\,000 & \no no pieces \\
\addlinespace
Sound lost at a join & 31 samples at 44.1\,kHz, from the piece length; 0.65--0.74\,ms from the tones of DOW-UAP-PR113 & \yes 31.00 samples, all seven joins & \yes 31.00 samples, the second to seventh joins; 940.87 samples (21.3\,ms) at the first & \no none \\
\addlinespace
Mark after a join & a frame decoded alone; frame phase alternating between 512 and 0; sine window (residual 1.4--3.6\,\%) & \multicolumn{2}{@{}P{5.9cm}@{}}{\yes a frame decoded alone; frame phase alternating between 512 and 0; Kaiser--Bessel-derived window, as in the test video (residual 1.3\,\%)} & \no none \\
\addlinespace
First piece & as long as the others, counted from the first sample of the file; the first join of DOW-UAP-PR113 lost 0.74\,ms & \yes as long as the others & \no 31 samples longer than the others & \no no pieces \\
\addlinespace
Start of the sound & one AAC frame late in DOW-UAP-PR36 and PR-002 & \yes one AAC frame late throughout & \no one AAC frame late in the first piece, then on time & \no 2112 samples late throughout \\
\addlinespace
Frame timing of the picture & DOW-UAP-PR113 (30 frames per second): a repeat every 90.09 frames, or 3.003\,s. DOW-UAP-PR42 (30.303 frames per second): a repeat every 91 frames & \multicolumn{2}{@{}P{5.9cm}@{}}{\yes 30.303 frames per second; a repeat every 91 frames, or 3.003\,s} & \yes 30.303 frames per second on average; a repeat every 91 frames \\
\bottomrule
\end{tabular}
\end{table}

\emph{The operations.} Supplementary
Table~\ref{tab:ppttrials} lists the trials of the four operations that the main Methods name. With the release's encoding applied afterward (AAC at 96\,kb/s and 48\,kHz),
the first trial gives pieces of 881\,969 samples with the mark of a frame decoded alone after each join. Where the
converter is flushed at the end of each piece, the pieces are 882\,000 samples long and nothing is lost.

\begin{table}[!htbp]
\caption{Trials to reproduce the 20-s joins. Each trial cut a test recording, encoded as AAC at 48\,kHz, into pieces of
20\,s. The released files have pieces of 881\,969 samples at 44.1\,kHz with the mark of a frame decoded alone after
each join. A check (\yes\unskip) marks a result that matches them and a cross (\no\unskip) one that does not; the export
from Office LTSC 2024 differs only in its first piece (Supplementary Table~\ref{tab:pptmarks}).}
\label{tab:ppttrials}
\centering\small\setlength{\tabcolsep}{4pt}
\begin{tabular}{@{}P{7.6cm}P{3.2cm}P{4.0cm}@{}}
\toprule
Trial & Piece length at 44.1\,kHz & Mark after each join \\
\midrule
Seek every 20\,s, decode each piece without the frame before it, convert to 44.1\,kHz with the Speex converter (version 1.2rc1, quality 4) without flushing it, and join end to end & \yes 881\,969, every piece & \yes present, alternating; sine curve for a recording encoded by FAAC (residual 2.0\,\%) \\
\addlinespace
GStreamer 1.8.3, a flushing seek for each piece, the piece ending without an end of stream & \no 881\,969 and 881\,970, alternating & \yes present \\
\addlinespace
GStreamer 1.8.3, each piece ending in an end of stream, which flushes the converter & \no 882\,000 & \yes present; nothing lost \\
\addlinespace
GStreamer Editing Services 1.8, six clips of 20\,s & \no 882\,000 & \yes present; nothing lost \\
\addlinespace
One clip in GStreamer Editing Services 1.8, or a plain transcode in GStreamer 1.8 & \no no joins & \no none \\
\addlinespace
PowerPoint's video export, PowerPoint for Microsoft 365 (version 2611) & \yes 881\,969, every piece & \yes present, alternating \\
\addlinespace
PowerPoint's video export, Microsoft Office LTSC Professional Plus 2024 & \yes 881\,969; the first piece 882\,000 & \yes present, alternating \\
\addlinespace
PowerPoint's video export, PowerPoint for Mac (version 16.115.3) & \no no joins; the sound stays at 48\,kHz & \no none \\
\bottomrule
\end{tabular}
\end{table}

\emph{The test of PowerPoint.} The main Methods describe the test video, the three exports, and how the joins and the
sound lost at each were measured, the latter by cross-correlation with the test video's sound. The test video is 1280
by 720 pixels and shows a frame counter. One channel of its sound holds a steady offset and the other noise with a
1-kHz tone, and FFmpeg, which encoded it, writes Kaiser--Bessel-derived windows. Each presentation was a single 16:9
slide, exported with ``Create a Video'' at Full HD (1080p)~\cite{MSPowerPointVideo}: by C.B. with Microsoft Office LTSC
Professional Plus 2024 and by O.E. with PowerPoint for Microsoft 365, version 2611, both for Windows, and by R.K. with
PowerPoint for Mac, version 16.115.3 (build 26112915). Supplementary Table~\ref{tab:pptmarks}
compares the three exports with the released files. Both
Windows exports carry the marks of the released files, except that one export's first piece differs (below) and the curve
after each join is that of the Kaiser--Bessel-derived window (the sine curve leaves 10\,\%), as the test video's
encoder predicts. PowerPoint's own encoder writes sine windows (6370 and 6365 of each export's 6462 frames). All three pictures run
at 30.303 frames per second. The frame times of the two Windows exports are whole multiples of 33\,ms, and the Mac
export stores its frames as 20, 20, 20, 20, and 19 units of 1/600\,s in an unbroken cycle, which is 33\,ms rounded to
its time base (mean 33.000\,ms). Of the 52, 64, and 63 repeated frames in the three exports, in the order above, 50,
52, and 52 lie on a grid of 91 frames (3.003\,s), which is the rate at which a picture of 29.97 frames per
second must repeat a frame with 33-ms frame timing. The frame of each export is the slide, 1920 by 1080 pixels, with the video
where it sat on the slide: at its own 1280 by 720 pixels in the middle of the slide in the export from Office LTSC 2024, and over
the whole slide in the other two.

\emph{The export from PowerPoint for Mac.} This export has no joins. Its sound is AAC at 48\,kHz, the rate of the test
video. The same cross-correlation gives a delay of 2112 samples (44\,ms) in every window from the first second to the
last, so no sound is lost;
2112 samples is the start-up delay of Apple's AAC encoder, and the export's edit list does not remove it. Scaled by
0.80 (the export is 1.9\,dB quieter) and delayed by 2112 samples, the test video's steady channel matches the export's
to 0.1\,\% of its level, with no change near any multiple of 20\,s, and no dip in the steady channel falls below half
its level. The curve of a frame decoded alone fits at none of the seven places where a join would fall (residuals of
24--31\,\% of the level for the four window templates, against 1.3\,\% at the joins of the Windows exports). The export's AAC encoder writes sine windows (all
7031 frames; 7027 long). Its tags name Apple's Core Media, and its picture is H.264 High profile, where the Windows
exports are Constrained Baseline. The Mac version also stops the video at the slide's timing, where the Windows
versions play the whole video: R.K.'s first export, from a slide set to advance after 2.35\,s, ended after 2.38\,s, and
the export used here is from a slide set to advance after 155\,s. So the 33-ms frame timing is PowerPoint's on both
systems, but the 20-s joins and the conversion to 44.1\,kHz come from the export for Windows.

\emph{The first piece.} The two Windows versions differ at the first join (Supplementary Table~\ref{tab:pptmarks}). The test video's sound track carries an instruction
to skip its first 1024 samples, which FFmpeg writes so that a player discards the encoder's first frame. The export
from version 2611 does not follow this instruction anywhere: its sound is 941 samples late throughout, which is one AAC
frame at 48\,kHz, and every piece including the first is 881\,969 samples long. The
released files agree with it. The export from Office LTSC 2024 is one frame late in its first piece only, after
which its sound is on time. This is consistent with that version ignoring the
instruction at the start of the video and following it after each seek.

\emph{The picture.} DOW-UAP-PR113 is released at 30 frames per second. By the toolkit's rule for repeated frames, 54 of
its 129 repeats lie within 3 frames of a grid of 90.09 frames, which is 3.003\,s, and the grid keeps its phase through
the eight joins in the sound. DOW-UAP-PR42 is silent and is the only one of the 181 released videos at 30.303 frames per
second (132 are at 30, 32 at 29.97, and the other 16 at 10 to 25 or at 60). Each of its frames lasts exactly 33\,ms. By
the count used on the export, it holds a run of 91 repeats spaced 91.0 frames apart on average (75 spacings of exactly
91 frames, four of 90, four of 92, and seven where one repeat was not counted), from its 3rd frame to its 8831st of
8884.

\emph{The search for the frame timing.} The main Methods describe the search of all 181 released videos at two periods,
3.003 and 3.300\,s, and Table~1 of the main text lists the 27 videos that show the frame timing, with the Rayleigh statistic
$z$ at the period and the largest value at the control periods. A free search for the
best period cannot be used, because a regular series of repeats scores equally at every whole fraction of its period. In the 25 videos with the first period, the fitted period is
2.996--3.008\,s (median 3.004\,s). DOW-UAP-PR36 and DOW-UAP-PR44, whose sound carries the joins, repeat 22\,\% and
32\,\% of their frames, which hides any cadence, and the picture of PR-002 is nearly still. Six more videos reach $z$ of 15 or more at one of the two periods
but less than twice their largest control, and are not counted: DOW-UAP-PR054 (27.3 against a largest control of 14.9),
DOW-UAP-PR074 (29.7 against 30.5), DOW-UAP-PR080 (23.2 against 13.4), DOW-UAP-PR091 (22.5 against 13.1), and AARO's
PR-018 (22.3 against 13.9) at 3.003\,s, and DOW-UAP-PR133 (15.2 against 18.9) at 3.300\,s. All three exports show
the frame timing as exported ($z = 51.8$, 38.3, and 43.6, largest controls 0.6, 1.4, and 1.2) and after conversion to 30
frames per second ($z = 50.8$, 37.3, and 44.3, largest controls 0.8, 1.7, and 1.1). The Mac export is scored at its
mean frame rate, 30.303 frames per second, because its file gives its time base, 600 per second, as its frame rate; none
of the 181 released videos is stored this way.

\bibliographystyle{unsrtnat}
\bibliography{refs}


\begin{center}
{\footnotesize Supplementary Information 2 for ``Sound tracks of government-released videos of unidentified anomalous phenomena
reveal how the videos were recorded, copied, and processed'' by J. Haqq-Misra, R. Kopparapu, O. Eldadi, C. Blanco,
A. Delacroix, M. Shermer, and A. Loeb}\\[6pt]
{\Large\bfseries How to redact a sensor video and change nothing else}
\end{center}

\noindent Exporting a PowerPoint slide as a video is not recommended, as this redraws every frame and changes the sound. Instead,
redact only the pixels under each box, keeping the integrity of the other pixels, the timing, and the sound. The four options below are ways to do this.

\partbar{1}{With commercial forensic software}

\noindent Commercial programs for forensic video analysis offer redaction. One example is Amped FIVE
(\href{https://ampedsoftware.com/five}{\mbox{ampedsoftware.com/five}}), a courtroom-admissible image and video forensic suite. According to its description, Amped FIVE can blacken an area, save
a lossless file (FFV1), keep each frame's time, and silence a span of sound or cover it with a tone.

\partbar{2}{With mcDonald in a window}

\noindent\colorbox{tint}{\parbox{\dimexpr\textwidth-2\fboxsep}{\rule[-3pt]{0pt}{12pt}%
\textbf{Download:} the free mcDonald UAP Toolkit, at
\href{https://mcdonald.bluemarblespace.org/}{\textbf{mcdonald.bluemarblespace.org}}}}

\medskip
{\centering\begin{tikzpicture}
\node[anchor=south west,inner sep=0](img){\includegraphics[width=\shotwidth]{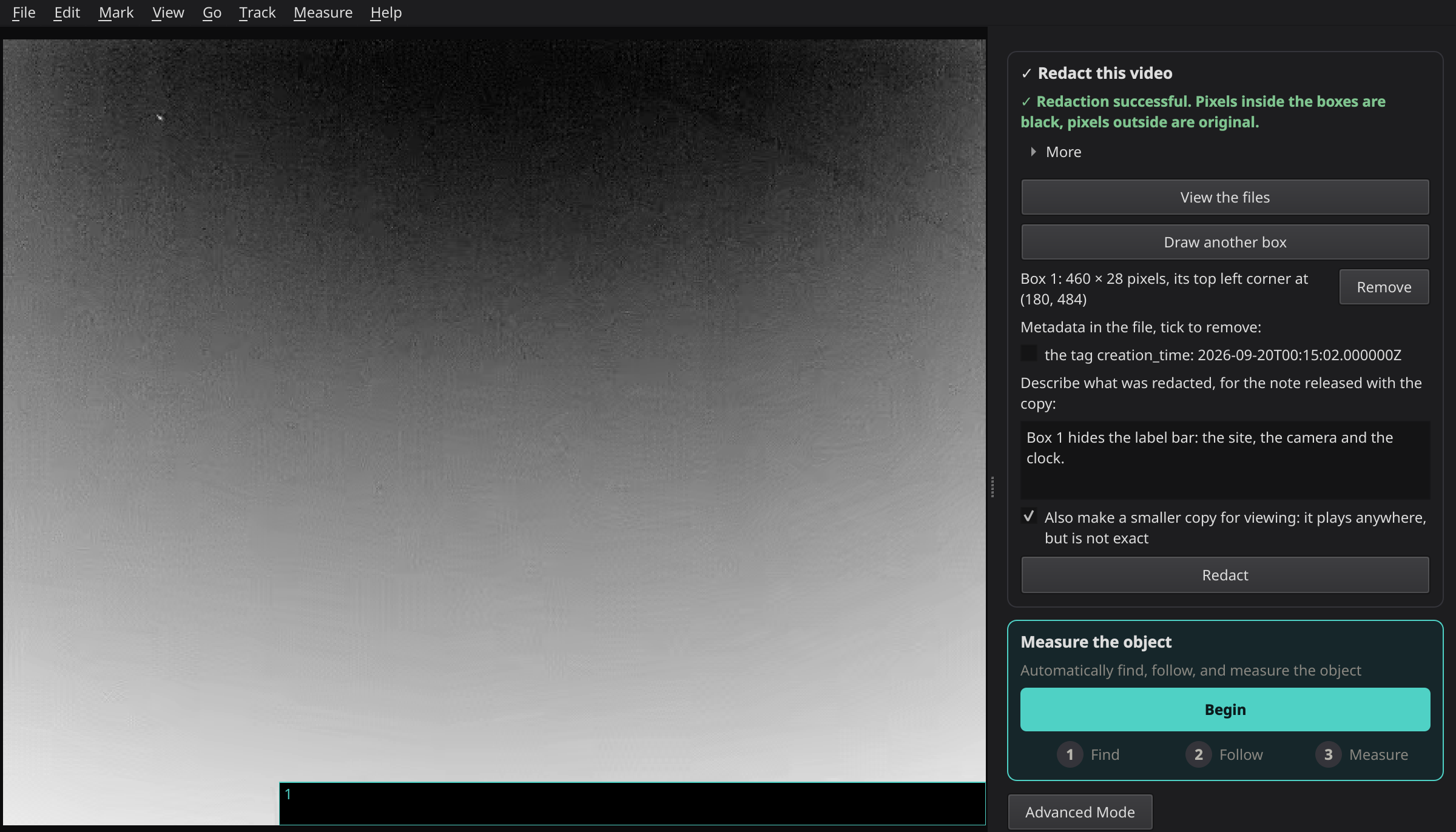}};
\begin{scope}[x={(img.south east)},y={(img.north west)},>=stealth]
\tikzset{c/.style={circle,fill=callout,draw=black,line width=0.4pt,inner sep=1.3pt,minimum size=14pt,
  font=\footnotesize\bfseries}, a/.style={->,draw=callout,line width=1.2pt}}
\node[c](n1) at (0.020,0.925){1};
\node[c](n2) at (0.046,0.925){2};
\draw[a](n1.north) -- (0.020,0.968);
\node[c](b3) at (0.172,0.034){3};
\draw[a](b3.east) -- (0.190,0.034);
\draw[white,line width=0.8pt] (0.109,0.860) circle (6pt);
\node[white,font=\scriptsize\bfseries,anchor=west] at (0.119,0.860) {bird};
\node[c](n7) at (0.658,0.866){7};  \draw[a](n7.east) -- (0.697,0.866);
\node[c](n8) at (0.658,0.764){8};  \draw[a](n8.east) -- (0.697,0.764);
\node[c](n3) at (0.658,0.710){3};  \draw[a](n3.east) -- (0.697,0.710);
\node[c](n4) at (0.658,0.576){4};  \draw[a](n4.east) -- (0.700,0.576);
\node[c](n5) at (0.658,0.448){5};  \draw[a](n5.east) -- (0.697,0.448);
\node[c](n6) at (0.658,0.309){6};  \draw[a](n6.east) -- (0.697,0.309);
\end{scope}
\end{tikzpicture}\par}

{\footnotesize\noindent The mcDonald window after one redaction: an infrared video of a bird (circled; Galileo Project, DOI
10.5281/zenodo.23021686), one box over its label bar.}

\begin{enumerate}[label={},leftmargin=1.9em,itemsep=3pt]
\item[\num{1}] \ui{File\then Open a video\ldots}: choose the sensor's own file, then \ui{Open this segment}. Any
segment will do: the redaction will apply to the whole video.
\item[\num{2}] \ui{File\then Redact this video\ldots}
\item[\num{3}] \ui{Draw a box}, then drag over what must be redacted. For another area, \ui{Draw another box}.
\item[\num{4}] Under \ui{Metadata in the file}, tick what to remove, such as a place.
\item[\num{5}] Describe what was redacted, for the note released with the copy.
\item[\num{6}] \ui{Redact}.
\item[\num{7}] Look for the green \ui{\checkmark\ Redaction successful.}
\item[\num{8}] \ui{View the files}. The folder includes the redacted video, its viewing copy, and the note:\\
\texttt{NAME\_redacted.mp4}, \texttt{NAME\_redacted\_viewing\_copy.mp4}, \texttt{NAME\_redaction\_note.txt}
\end{enumerate}

\noindent{\small The redacted video retains every pixel, so it is a larger file. The viewing copy is smaller in size, but it is not exact.}

\newpage
\partbar{3}{On the command line, with mcdonald}

\noindent Perform the same redaction from a terminal.

\begin{SaveVerbatim}{cmdredact}
mcdonald redact ORIGINAL.mp4 --box X,Y,W,H --out FOLDER
\end{SaveVerbatim}
\begin{SaveVerbatim}{cmdcheck}
mcdonald redact --check ORIGINAL.mp4 COPY.mp4 --box X,Y,W,H
\end{SaveVerbatim}
\begin{enumerate}[label={},leftmargin=1.9em,itemsep=8pt]
\item[\stepnum{1}] Redact, with the box's top left corner (X,Y) and its width and height (W,H), in pixels:
\cmdbox{cmdredact}
\item[\stepnum{2}] Add what you need:\par\smallskip
{\small\renewcommand{\arraystretch}{1.2}\begin{tabular}{@{}>{\ttfamily}p{1.75in}l@{}}
-{}-box X,Y,W,H & Another box. Repeat for each one.\\
-{}-box X,Y,W,H,N0-N1 & A box on frames N0 to N1 only.\\
-{}-mute T0-T1 & Silence the sound from T0 to T1 seconds.\\
-{}-tone T0-T1 & Cover the sound from T0 to T1 seconds with a tone.\\
-{}-drop place & Leave out the place in the metadata.\\
-{}-drop d & Leave out a data stream, such as a sensor's KLV metadata.\\
-{}-note "TEXT" & Say what was redacted, for the note.\\
-{}-viewing-copy & Also make a smaller copy for viewing.\\
\end{tabular}}
\item[\stepnum{3}] Look for \ui{\checkmark\ Redaction successful.}
\item[\stepnum{4}] The folder includes the redacted video, its viewing copy, the note, and a record:\\
{\small\texttt{ORIGINAL\_redacted.mp4}, \texttt{ORIGINAL\_redacted\_viewing\_copy.mp4},\\
\texttt{ORIGINAL\_redaction\_note.txt}, \texttt{ORIGINAL\_redaction.json}}
\end{enumerate}

\medskip
\noindent To check a copy made any other way against the original, such as with other software or a PowerPoint
export, give its boxes:
\cmdbox{cmdcheck}

\subsection*{Tests: mcDonald redact versus PowerPoint export}

\noindent{\small Tests were conducted on on (i) an infrared video with no sound (Galileo flyer 1, 60 frames a second; DOI 10.5281/zenodo.23021686) and (ii) a test video with sound (29.97 frames a second; the main text's test), each exported
with PowerPoint for Windows and for Mac.}\par\medskip
\noindent{\renewcommand{\arraystretch}{1.3}%
\begin{tabular}{@{}P{0.9in}P{2.55in}P{3.15in}@{}}
\toprule
 & \textbf{Redacted with mcDonald} & \textbf{Exported from PowerPoint} \\
\midrule
Pixels & \yes All kept outside the boxes & \no All drawn again, on a 1920~$\times$~1080 slide \\
\addlinespace[2pt]
Frames & \yes All kept, each at its own time & \no Retimed to 30.3 a second: half the infrared video's frames lost,
and a frame of the test video repeated every~3~s\newline
\no More lost at irregular times, in 3 of the 5 exports \\
\addlinespace[2pt]
Sound & \yes All kept. Muting one second replaced only the 49 compressed frames that carry it & \no Encoded
again. On Windows, also resampled to 44.1~kHz and cut into 20-s pieces \\
\bottomrule
\end{tabular}}

\newpage
\partbar{4}{On the command line, without mcdonald}

\noindent This section provides the same steps as options 2 and 3 take, but with the free tools ffmpeg and ffprobe (tested with version 7.1) in a bash shell: the Terminal on a Mac or Linux, or WSL or Git Bash on Windows. Replace ORIGINAL.mp4 with the sensor's file. The pair X,Y is each box's top left corner and W,H its width and height, in pixels.

\begin{enumerate}[label={},leftmargin=1.9em,itemsep=5pt]
\item[\stepnum{1}] Start from the sensor's own file, and record its checksum, a fingerprint of its bytes.
\begin{Cmd}
sha256sum ORIGINAL.mp4 > ORIGINAL.sha256          # on a Mac without sha256sum: shasum -a 256
\end{Cmd}

\item[\stepnum{2}] List what the file carries: its streams, any thumbnail, its tags (such as a place), its chapters,
and the time base of its frames.
\begin{Cmd}
ffprobe -v error -show_chapters -of compact -show_entries \
  stream=index,codec_type,codec_name,time_base:stream_disposition=attached_pic:stream_tags:format_tags \
  ORIGINAL.mp4
\end{Cmd}

\item[\stepnum{3}] Hide each area with a solid black box whose position and size are even numbers of pixels.
\begin{Cmd}
drawbox=x=X:y=Y:w=W:h=H:color=black:t=fill                                  # one box
drawbox=x=X:y=Y:w=W:h=H:color=black:t=fill,drawbox=...                      # two boxes
drawbox=x=X:y=Y:w=W:h=H:color=black:t=fill:enable='between(t,T0,T1)'        # from T0 to T1 seconds only
\end{Cmd}

\item[\stepnum{4}] Encode the frames again losslessly, each at its own time, and copy the sound and other streams
unchanged.
\begin{Cmd}
ffmpeg -i ORIGINAL.mp4 -map 0:V -map 0:a? -map 0:s? -map_metadata 0 -map_chapters 0 \
  -vf "drawbox=x=X:y=Y:w=W:h=H:color=black:t=fill" \
  -c copy -c:v libx264 -qp 0 \
  -fps_mode passthrough -enc_time_base demux -video_track_timescale N \
  REDACTED.mp4
# N: the time base of step 2 is 1/N.   HEVC video: -c:v libx265 -x265-params lossless=1 -tag:v hvc1
\end{Cmd}

\item[\stepnum{5}] Leave out anything that must not be released, such as a place in the tags, a sensor's
Key-Length-Value (KLV) metadata stream, or a thumbnail.
\begin{Cmd}
# Step 4 already leaves out metadata streams (add -map 0:d? to keep them) and thumbnails (-map 0:V).
-metadata location=        # added to step 4: removes the place
-map_metadata -1           # in place of -map_metadata 0: removes every tag
\end{Cmd}

\item[\stepnum{6}] Mute any sound that should not be released, such as speech, over its own span only.
\begin{Cmd}
-af "volume=0:enable='between(t,T0,T1)'" -c:a pcm_s16le      # added to step 4, for PCM sound
# For AAC sound, ffmpeg would encode the whole track again; mcdonald redact --mute (option 3) does not.
\end{Cmd}

\item[\stepnum{7}] Check that the redacted file is the original with the boxes and nothing else.
\begin{Cmd}
B="drawbox=x=X:y=Y:w=W:h=H:color=black:t=fill"                # the boxes of step 4
F="-fps_mode passthrough -enc_time_base demux -f framemd5 -"
ffmpeg -v error -i ORIGINAL.mp4 -map 0:V:0 -vf "$B" $F > original_with_boxes.md5
ffmpeg -v error -i REDACTED.mp4 -map 0:V:0 $F > redacted.md5
diff original_with_boxes.md5 redacted.md5 && echo "picture: the original with the boxes, every frame at its time"
# if it has sound:
ffmpeg -v error -i ORIGINAL.mp4 -map 0:a -c copy -f framemd5 - > original_sound.md5
ffmpeg -v error -i REDACTED.mp4 -map 0:a -c copy -f framemd5 - > redacted_sound.md5
diff original_sound.md5 redacted_sound.md5 && echo "sound: every coded frame the original's"
# then step 2's ffprobe on REDACTED.mp4: what it carries now
\end{Cmd}

\item[\stepnum{8}] Release a note beside the file that gives each box, what was removed, the tools, and both files'
checksums.
\begin{Cmd}
sha256sum ORIGINAL.mp4 REDACTED.mp4 >> redaction_note.txt
ffmpeg -version | head -1 >> redaction_note.txt
# and, in your own words, each box and what it hides
\end{Cmd}

\item[\stepnum{9}] Label any smaller copy for viewing as a viewing copy, and release it beside the redacted file.
\begin{Cmd}
ffmpeg -i REDACTED.mp4 -map 0 -c copy -c:v libx264 -crf 18 -pix_fmt yuv420p -fps_mode passthrough \
  -metadata comment="A viewing copy: smaller, and not exact" REDACTED_viewing_copy.mp4
\end{Cmd}
\end{enumerate}